\documentclass[aps,pre,amsmath,amsart,amsfonts,floatfix,superscriptaddress]{revtex4-1}
\usepackage{graphicx,graphics}
\usepackage[T1]{fontenc}
\usepackage[english]{babel}
\usepackage{amsmath}
\usepackage{amssymb}
\usepackage[utf8]{inputenc}
\usepackage{hyperref}
\usepackage{subcaption}
\usepackage{float}
\usepackage{booktabs}
\usepackage{xcolor}

\usepackage{comment}

\newcommand{\beq}{\begin{equation}}
\newcommand{\eeq}{\end{equation}}
\newcommand{\beqd}{\begin{displaymath}}
\newcommand{\eeqd}{\end{displaymath}}
\newcommand{\beqa}{\begin{eqnarray}}
\newcommand{\eeqa}{\end{eqnarray}}

\renewcommand\appendix{\par
  \setcounter{section}{0}
  \setcounter{subsection}{0}
  \setcounter{figure}{0}
  \setcounter{table}{0}
  \renewcommand\thesection{Appendix \Alph{section}}

  \renewcommand\thefigure{\Alph{section}\arabic{figure}}
  \renewcommand\thetable{\Alph{section}\arabic{table}}
}

\begin{document}

\title{Non-reciprocal consumer–resource dynamics beyond the classical niche paradigm}

\author{Paul Duruisseau}
\affiliation{Laboratoire Mati\`ere et Syst\`emes Complexes (MSC),
Universit\'e Paris Cit\'e \& CNRS (UMR 7057), 75013 Paris, France}
\email{paul.duruisseau@u-pariscite.fr}

\author{Ada Altieri}
\email{ada.altieri@u-pariscite.fr}
\affiliation{Laboratoire Mati\`ere et Syst\`emes Complexes (MSC),
Universit\'e Paris Cit\'e \& CNRS (UMR 7057), 75013 Paris, France}

\begin{abstract}
When does competition for resources lead to stable coexistence, and when does it generate persistent fluctuations? We address this question through a dynamical mean-field theory of the non-reciprocal MacArthur consumer-resource model, in which resource depletion and consumer growth are governed by distinct, correlated interaction matrices. Using a generating functional approach, we derive effective stochastic processes that retain the full retarded feedback between consumers and resources in the thermodynamic limit. For logistic resource growth, a linear perturbation analysis reveals that the onset of collective instability is controlled by the interplay between interaction reciprocity and the ratio of surviving consumers to non-depleted resources. For more general supply mechanisms, including sublinear growth and chemostat dynamics, this threshold is further modulated by a factor quantifying the heterogeneity of individual resource responses. These results connect ecological selection to dynamical stability and clarify how resource renewal shapes coexistence in non-reciprocally interacting communities.
\end{abstract}

\maketitle

\section{Introduction}

Microbial communities in ocean surface waters, soils, and the human gut harbour hundreds to thousands of coexisting species, despite the apparently limited number of available resources \cite{alberts2012concepts, sunagawa2015, goldford2018, turnbaugh2007human}. Under the classical assumptions of resource competition, the competitive exclusion principle states that the number of coexisting consumer species at equilibrium cannot exceed the number of independently limiting resources \cite{gause2019, hardin1960competitive, hutchinson1961paradox}. The remarkable diversity observed in natural ecosystems, often accompanied by large and irregular temporal fluctuations, thus raises fundamental questions about the mechanisms sustaining coexistence beyond equilibrium. Whether such fluctuations require external environmental forcing or can instead emerge spontaneously from the interaction structure of the community itself remains a central open question in theoretical ecology.

Statistical physics provides a natural framework for capturing the emergent properties of ecosystems composed of
many species with heterogeneous traits
\cite{bunin2017, advani2018statistical, tikhonov2017collective, birolibunin,
allesina2015, galla2006, pearce2020stabilization, altieri2025unveiling, azaele2025recent, dinelli2026}. Rather than specifying every individual detail, disordered ecological models describe their statistical structure and derive the collective behaviour that emerges in the large-system limit. Random Lotka–Volterra models have been particularly fruitful in this respect, revealing how interaction heterogeneity and non-reciprocity govern transitions between stable equilibria, multiple attractors, and persistent fluctuations\cite{diederich1989replicators, 
biscari1995replica,
barbier2018generic,
bunin2017, roy2019numerical, 
birolibunin, 
altieri2021properties,  altieri2022effects, ros1, arnoulx2023aging, mahadevan2025continual, poley2023, allesina2026one}.

In many biological contexts, however, resource dynamics cannot be neglected: the abundance of nutrients, prey, or other limiting factors evolves on timescales comparable to those of consumer populations, and explicitly tracking this feedback is essential to capture the full range of ecological outcomes. Resource–consumer models are designed precisely for this purpose. In the original MacArthur framework \cite{macarthur}, species compete indirectly through shared resources: each species depletes the resources it consumes, reducing the growth rate of all others that rely on the same supply. A central assumption is that the depletion and growth
coefficients share a reciprocal structure, which allows for an optimisation description of the equilibrium community and strongly constrains its
dynamics \cite{tikhonov2017collective, altieri2019constraint,
marsland2020, aparicio2023feasibility}. 
Yet these two coefficients
encode distinct biological processes: the impact of a consumer on a
resource reflects foraging behaviour, while the resulting growth benefit
reflects metabolic efficiency. Allowing them to differ introduces a
natural source of non-reciprocity into an otherwise purely competitive
community, together with non-trivial dynamical consequences.

Once reciprocity is broken, the energy landscape formalism is lost, and overall convergence to equilibrium is no longer guaranteed.
Recent work on asymmetric consumer--resource models has established
transitions to persistent fluctuations and chaos as the correlation
between depletion and growth coefficients decreases \cite{liu2025, rowland2025resource, blumenthal2024phase}.
In particular, the stability conditions for logistic and chemostat supply functions have been derived through the cavity method
\cite{rowland2025resource, rowland2026resource}. These results establish non-reciprocity as a mechanism
by which resource competition can generate complex dynamics even in a constant environment. The dynamical implications of non-reciprocity extend beyond purely ecological timescales, as recently pointed out in an eco-evolutionary context: in \cite{mahadevan2025continual}, it has been shown that an asymmetric consumer--resource model can sustain a \emph{Red Queen phase} of continual species turnover, persisting even when resources are fast enough to be integrated out. Our focus here is different: we investigate how ecological dynamics alone --- with resources treated on the same footing as consumer species --- impact the stability boundary between stable coexistence and persistent fluctuations.

Two aspects of this picture, however, remain only partially understood.
First, while prior approaches prescribe the composition of the surviving
community \emph{a priori}~\cite{liu2025}, the consumers and resources
that actually persist are correlated with the same random coefficients
that determine their stability: the community is \emph{selected} by the
dynamics, and any stability analysis must account for this ecological
selection. Second, the dependence of the dynamical regimes on the ratio
of species to resources has not been systematically explored over a broad
parameter range, and the role of nonlinear resource supply functions has
not been incorporated into a dynamical framework.

Here we address both points through a generating functional approach to a
disordered consumer--resource model in which depletion and growth are
governed by distinct, correlated Gaussian matrices. In the thermodynamic
limit at fixed ratio $\gamma = M/S$, we derive exact coupled effective
stochastic processes that retain the retarded feedback between consumers
and resources and the fluctuations generated by heterogeneous
interactions, without requiring resources to relax instantaneously.
Their statistics are determined self-consistently by the abundance
correlations and response functions of the community. Within the
fixed-point regime, a linear perturbation analysis yields the dynamical
stability threshold: the system loses stability when $S_a/M_a \geq
\Gamma^2$, where $\Gamma$ is the correlation between depletion and
growth coefficients and $S_a$, $M_a$ stand for the surviving species
and resources. Our result, derived from a fully dynamical formalism,
coincides with the static cavity threshold of
Refs.~\cite{blumenthal2024phase, rowland2025resource}, while making
manifest that both the surviving community and its stability are
determined self-consistently by the dynamics, a feature that cannot
be captured in a purely static approach. For more general resource
supply functions the threshold is further modulated by a factor
$\mathcal{A} \leq 1$, a Cauchy--Schwarz ratio that captures the
heterogeneity of individual resource responses. We establish the phase
diagram for different values of the correlation between depletion and
growth rates and, notably, across a broad range of values of the ratio
of resources to species. We further characterise the finite-size
scaling of the phase boundaries.

The paper is organised as follows. In Section~\ref{sec:model} we define
the asymmetric MacArthur consumer--resource model.
Section~\ref{sec:dmft} presents the generating functional approach, the
effective single-component processes, and the stability analysis.
Section~\ref{sec:phase} reports the phase diagram and finite-size
scaling. Finally, in Section~\ref{sec:conclusions} we outline our main conclusions and future directions.

\section{Definition of the model}
\label{sec:model}

The asymmetric MacArthur Consumer--Resource Model (aMCRM) consists of a
set of equations coupling $S$ consumers (also denoted as species) and $M$
resources. The consumption of resource $\alpha$ by species $i$ is
described by the coefficient $C_{i\alpha}$, while the growth of
species $i$ following consumption of resource $\alpha$ is described by
$G_{i\alpha}$. Each entity also has a term governing its intrinsic
dynamics: we introduce the mortality rate $m_i$ for each species $i$ and
the resource supply $f_{\alpha}(R_{\alpha})$ for each resource. The
mortality rates $m_i$ are drawn independently from a Gaussian distribution
with mean $\langle m_i \rangle = m$ and variance $\text{cov}(m_i, m_j) =
\delta_{ij} \sigma_m^2$. Auxiliary fields $h_{R_{\alpha}}$ and $h_{S_i}$ are introduced to properly define the response functions.

\begin{equation}
    \dot{R}_{\alpha} = f_{\alpha}(R_{\alpha}) - R_{\alpha}
    \left( \sum_i C_{i\alpha}S_i - h_{R_\alpha} \right)
\end{equation}

\begin{equation}
    \dot{S}_i = S_i \left( \sum_{\alpha}G_{i\alpha}R_{\alpha} -m_i
    + h_{S_i} \right)
\end{equation}

Unlike the original MacArthur model~\cite{macarthur1970}, where a single
matrix governs both resource depletion and consumer growth, here these
are described by two distinct matrices $C_{i\alpha}$ and $G_{i\alpha}$.
Their relation determines the degree of reciprocity:
\begin{equation}
    G_{i\alpha} = A_i C_{i\alpha} B_{\alpha} \,.
\end{equation}
Here $B_\alpha$ denotes the mass in grams of one unit of resource $\alpha$, while $A_i$ represents the number of individuals of species $i$ supported by one gram of resource biomass. The classical MacArthur model assumes that resource depletion and the corresponding contribution to consumer growth are related through these conversion factors. By appropriately rescaling consumer and resource abundances, one can absorb these factors into the definition of the dynamical variables, thereby recovering a reciprocal interaction structure, $G_{i\alpha}=C_{i \alpha}$. Under suitable conditions, this reciprocal structure guarantees the existence of a unique fixed point~\cite{macarthur1970, altieri2019constraint, marsland2020}.

A direct consequence of this reciprocal structure emerges in the adiabatic limit, where resources relax much faster than consumers. Eliminating the resource degrees of freedom yields an effective Lotka--Volterra model with symmetric interspecific interaction coefficients \cite{altieri2025unveiling, cui2024houches}.

To account for non-reciprocal interactions, we consider:
\begin{equation}
    C_{i\alpha} = \frac{\mu}{M} + \frac{\sigma_c}{\sqrt{M}} d_{i\alpha} \ , \hspace{1cm}
    G_{i\alpha} = \frac{\mu}{M} + \frac{\sigma_g}{\sqrt{M}} g_{i\alpha} \ .
\end{equation}

The pairs $\{d_{i\alpha}\}$ and $\{g_{i\alpha}\}$ are jointly Gaussian, with zero means and unit variances, and are independent across distinct index pairs $(i,\alpha)$, with:
\begin{equation}
    \left\langle d_{i\alpha} d_{j\beta} \right\rangle =
    \left\langle g_{i\alpha} g_{j\beta} \right\rangle =
    \delta_{ij} \delta_{\alpha \beta} \ , \hspace{1cm}
   \mathrm{cov}(d_{i\alpha}, g_{j\beta}) = \Gamma \delta_{ij}
   \delta_{\alpha \beta} \,.
\end{equation}

The parameter $\Gamma \in [-1,1]$ controls the degree of reciprocity:
$\Gamma = 1$ corresponds to the fully reciprocal (MacArthur) case \cite{macarthur1970},
$\Gamma = 0$ to purely uncorrelated matrices, and $\Gamma = -1$ to the
anti-reciprocal case. The scaling with $M$ ensures a proper thermodynamic
limit $M, S \to +\infty$ at fixed ratio $\gamma = M/S$.

Various types of resource supply can be considered depending on the
biological context, as summarised in Table~\ref{tab:supply}. Logistic
growth models self-limiting resources such as prey populations or
vegetation, where intrinsic growth saturates as abundance approaches a
carrying capacity $K$. Chemostat dynamics describe well-mixed
laboratory cultures or ocean mixed layers, where nutrients are
continuously supplied at rate $\ell$ and diluted at the same rate.
Constant supply applies when resources are replenished at a fixed rate
independently of their current abundance, as in some models of
abiotic nutrients.
Moreover, the sublinear case $f(R) = gR^k(K-R)$ with $0 < k < 1$ is of
particular biological relevance: across a wide range of ecosystems,
primary and secondary production have been found to scale sublinearly
with standing biomass~\cite{hatton2024diversity}, suggesting that
resource renewal rates follow a similar sublinear dependence on
abundance.

\begin{table}[h]
\centering
\caption{Common resource supply functions.}
\begin{tabular}{lll}
\toprule
\textbf{Model} & \textbf{Expression for $f(R)$} & \textbf{Fixed points} \\
\midrule
Logistic   & $f(R) = gR(K-R)$   & $R=0$ and $R\neq 0$ \\
Sublinear   & $f(R) = gR^k(K-R) \, , \, k>0$   & $R=0$ and $R\neq 0$ \\
Chemostat  & $f(R) = l(K-R)$    & $R\neq 0$ only \\
Constant supply & $f(R) = J$    & $R\neq 0$ only \\
\bottomrule
\end{tabular}
\label{tab:supply}
\end{table}

\section{Dynamical Mean-Field Theory analysis}
\label{sec:dmft}

A common strategy to simplify consumer--resource models relies on a separation of timescales, whereby resources are assumed to relax much faster than consumers. Their degrees of freedom can then be integrated out, giving rise to effective interactions between consumer species. In the reciprocal MacArthur model, this procedure yields a Lotka--Volterra system with symmetric interaction coefficients, whose dynamics are constrained by the existence of a Lyapunov function \cite{birolibunin, altieri2021properties}. Beyond the adiabatic regime, however, such a reduction neglects the time-dependent feedback between consumers and resources. In the presence of non-reciprocal interactions, this feedback may play a crucial role in shaping the collective dynamics and determining the onset of instabilities. Capturing these effects requires a theoretical framework that retains the full dynamics of both populations. To this end, we resort to dynamical mean-field theory (DMFT), which provides an effective stochastic description of the system while explicitly accounting for temporal correlations and memory effects.
Dynamical mean-field theory (DMFT) is a powerful method, which allows us to rephrase a fully connected, high-dimensional system of differential equations as a single-component stochastic process where the resulting noise and the other macroscopic order parameters are determined self-consistently \cite{galla2024generating, cugliandolo2023, roy2019numerical,
altieri2020dynamical}. 
All calculations below are carried out for logistic resource supply; a generalisation to arbitrary supply functions $f_\alpha(R_\alpha)$ is given in ~\ref{app:stability_logistic}.

\subsection{Generating functional formalism}

Throughout the following derivations, we adopt a compact notation to distinguish population indices from temporal arguments. Specifically, we write $X=\{X_i\}$
and $\underline{X} = \{X(t)\}_t$, as well as $\underline{\underline{A}}
= \{A(t,t')\}_{t,t'}$. Accordingly:

\begin{equation}
    X \cdot Y = \sum_i X_i Y_i
\end{equation}

\begin{equation}
    \underline{X} \, \underline{Y} = \int dt\, X(t) \cdot Y(t) 
\end{equation}

\begin{equation}
    \underline{X} \cdot \underline{Y} =
    \left\{ \sum_i  X_i(t) Y_i(t') \right\}_{t,t'}
\end{equation}

\begin{equation}
    \underline{\underline{A}} \, \underline{X} =
    \left\{ \int dt'\, A(t,t')X(t') \right\}_t
\end{equation}

\begin{equation}
    \underline{\underline{A}} \, \underline{\underline{B}} =
    \int dt\,dt'\, A(t,t')B(t,t')
\end{equation}
We define the generating functional
\begin{equation}
    \overline{Z(\underline{\Psi},\underline{\Phi})} =
    \overline{\left\langle \exp \left(i\bigl(\underline{\Psi}\,
    \underline{S} + \underline{\Phi}\, \underline{R}\bigr)\right)
    \right\rangle_{\mathrm{path}}}
\end{equation}
in which the upper bar denotes the average over the disorder, while the bracket stands for the average over the realised paths. For a given disorder configuration, the randomness of the trajectories is encoded in the initial conditions.

Before averaging over the disorder, the generating functional reads:
\begin{equation}
    Z(\underline{\Psi},\underline{\Phi}) =
    \int D\underline{R}\,D\underline{\hat{R}}\,D\underline{S}\,
    D\underline{\hat{S}}\;
    P_0(R(0))\,P_0(S(0))\;
    e^{\,i(\underline{\Psi}\,\underline{S}+\underline{\Phi}\,\underline{R})}
    \exp\!\left(i\int\!dt\left[
    \sum_{\alpha}\hat{R}_{\alpha}\,(\mathrm{eom})_{\alpha}
    +\sum_{i}\hat{S}_{i}\,(\mathrm{eom})_{i}
    \right]\right)
\end{equation}
where $(\mathrm{eom})_\alpha$ and $(\mathrm{eom})_i$ denote the
right-hand sides of the equations of motion for $R_\alpha$ and $S_i$
respectively, enforced via the Lagrange multipliers $\underline{\hat{R}}$
and $\underline{\hat{S}}$.
Explicitly, for logistic resource supply:

\begin{equation}
\begin{split}
    Z(\underline{\Psi},\underline{\Phi}) =
    \int & D\underline{R}\,D\underline{\hat{R}}\,D\underline{S}\,
    D\underline{\hat{S}}\;
    P_0(R(0))\,P_0(S(0))\;
   e^{\,i(\underline{\Psi}\,\underline{S}+\underline{\Phi}\,\underline{R})}
    \\
    & \times\exp\!\Bigg( i\!\int\!dt\,\bigg[
    \sum_{\alpha}\hat{R}_{\alpha}
    \!\left(\tfrac{\dot{R}_{\alpha}}{R_{\alpha}}
    - K_{\alpha} + R_{\alpha} + \sum_i C_{i\alpha}S_i
    - h_{R\alpha}\right) 
    +\,\sum_{i}\hat{S}_{i}
    \!\left(\tfrac{\dot{S}_i}{S_i}
    - \sum_{\alpha}G_{i\alpha}R_{\alpha}
    + m_i - h_{Si}\right)
    \bigg]\!\Bigg).
\end{split}
\end{equation}

\subsection{Order parameters}

Averaging over the disorder naturally requires the introduction of the following order parameters:
\begin{align}
    \underline{\underline{Q_R}} &= \frac{1}{M} \underline{R} \cdot
    \underline{R} \qquad &
    \underline{\underline{Q_S}} &= \frac{1}{S} \underline{S} \cdot
    \underline{S} \\
    \underline{\underline{K_R}} &= \frac{1}{M} \underline{R} \cdot
    \underline{\hat{R}} \qquad &
    \underline{\underline{K_S}} &= \frac{1}{S} \underline{S} \cdot
    \underline{\hat{S}} \\
    \underline{\underline{L_R}} &= \frac{1}{M} \underline{\hat{R}} \cdot
    \underline{\hat{R}} \qquad &
    \underline{\underline{L_S}} &= \frac{1}{S} \underline{\hat{S}} \cdot
    \underline{\hat{S}} \\
    \underline{M_R} &= \frac{1}{M} \underline{R} \cdot 1 \qquad &
    \underline{M_S} &= \frac{1}{S} \underline{S} \cdot 1 \\
    \underline{\lambda_R} &= \frac{1}{M} \underline{\hat{R}} \cdot 1
    \qquad &
    \underline{\lambda_S} &= \frac{1}{S} \underline{\hat{S}} \cdot 1 \ .
\end{align}
We refer the interested reader to \ref{app:disorder} for a complete derivation.
Then, collecting all order parameters in $\theta = \left( \underline{\underline{Q}},
\underline{\underline{K}}, \underline{\underline{L}}, \underline{M},
\underline{\lambda} \right)$, the generating functional can be recast as:

\begin{equation}
    \overline{Z(\underline{\Psi},\underline{\Phi})} =
    \int D\theta\, D\hat{\theta}\,
    \exp \left( S\, \mathcal{F}(\theta, \hat{\theta},
    \underline{\Psi}, \underline{\Phi})\right)
\end{equation}

with

\begin{equation}
    \psi = i \left( \gamma \bigl( \underline{\underline{\hat{Q}_R}}
    \,\underline{\underline{Q_R}} + \underline{\underline{\hat{K}_R}}
    \,\underline{\underline{K_R}} + \underline{\underline{\hat{L}_R}}
    \,\underline{\underline{L_R}} + \underline{\hat{M}_R}\,\underline{M_R}
    + \underline{\hat{\lambda_R}}\,\underline{\lambda}_R \bigr)
    + \underline{\underline{\hat{Q}_S}}\,\underline{\underline{Q_S}}
    + \underline{\underline{\hat{K}_S}}\,\underline{\underline{K_S}}
    + \underline{\underline{\hat{L}_S}}\,\underline{\underline{L_S}}
    + \underline{\hat{M}_S}\,\underline{M_S}
    + \underline{\hat{\lambda}_S}\,\underline{\lambda_S}\right)
\end{equation}

\begin{equation}
\begin{split}
    \phi &= -\tfrac{1}{2}\sigma_K^2 \gamma  \underline{\underline{L_R}}\,\underline{\underline{1}}
    - iK\gamma\underline{\lambda_R}\,\underline{1}  - \tfrac{1}{2}\sigma_m^2   \underline{\underline{L_S}}\,\underline{\underline{1}}
    + im\underline{\lambda_S}\,\underline{1}  +i\mu \left( \underline{\lambda_R}\,\underline{M_S}
    - \underline{\lambda_S}\,\underline{M_R} \right) +\\
    &\quad -\tfrac{1}{2}\sigma_c^2
    \underline{\underline{L_R}}\,\underline{\underline{Q_S}}
    - \tfrac{1}{2}\sigma_g^2
    \underline{\underline{L_S}}\,\underline{\underline{Q_R}}  + \Gamma \sigma_c \sigma_g
    \underline{\underline{K_S}}\,\underline{\underline{K_R}}^t
\end{split}
\end{equation}

and

\begin{equation}
\begin{split}
    \Omega &= \frac{1}{S} \log \int D\underline{R}\,D\underline{\hat{R}}\,
    D\underline{S}\,D\underline{\hat{S}}\, P_0\,
    e^{i(\underline{\Psi}\,\underline{S}+\underline{\Phi}\,\underline{R})}
    e^{i\underline{\hat{R}}\left(\frac{\underline{\dot{R}}}{\underline{R}}
    -(\underline{h_R}-\underline{R})\right)}
    e^{i\underline{\hat{S}}\left(\frac{\underline{\dot{S}}}{\underline{S}}
    -\underline{h_S}\right)} \\
    &\quad \times \exp \left( -i\underline{\underline{\hat{Q}_R}}
    \,\underline{R}\cdot\underline{R}
    -i\underline{\underline{\hat{K}_R}}
    \,\underline{R}\cdot\underline{\hat{R}}
    -i\underline{\underline{\hat{L}_R}}
    \,\underline{\hat{R}}\cdot\underline{\hat{R}}
    -i\underline{\hat{M_R}}\,\underline{R}\cdot 1
    -i\underline{\hat{\lambda}_R}\,\underline{\hat{R}}\cdot 1 \right) \\
    &\quad \times \exp \left( -i\underline{\underline{\hat{Q}_S}}
    \,\underline{S}\cdot\underline{S}
    -i\underline{\underline{\hat{K}_S}}
    \,\underline{S}\cdot\underline{\hat{S}}
    -i\underline{\underline{\hat{L}_S}}
    \,\underline{\hat{S}}\cdot\underline{\hat{S}}
    -i\underline{\hat{M_S}}\,\underline{S}\cdot 1
    -i\underline{\hat{\lambda}_S}\,\underline{\hat{S}}\cdot 1 \right).
\end{split}
\end{equation}

\subsection{Analysis in the thermodynamic limit}

In the thermodynamic limit $S \to \infty$, the probability measure for
$\theta$ concentrates at the saddle point: the order parameters turn out to be deterministic quantities whose values are obtained by extremising the
action $\mathcal{F}$. Stationarity with respect to $\theta$ gives
\begin{align}
    i\gamma \underline{\underline{\hat{Q}_R}}
    - \tfrac{1}{2}\sigma_g^2 \underline{\underline{L_S}} &= 0 \qquad &
    i \underline{\underline{\hat{Q}_S}}
    - \tfrac{1}{2}\sigma_c^2 \underline{\underline{L_R}} &= 0 \\
    i\gamma \underline{\underline{\hat{K}_R}}
    + \Gamma\sigma_c\sigma_g \underline{\underline{K_S}}^t &= 0 \qquad &
    i \underline{\underline{\hat{K}_S}}
    + \Gamma\sigma_c\sigma_g \underline{\underline{K_R}}^t &= 0 \\
    i\gamma \underline{\underline{\hat{L}_R}}
    - \tfrac{1}{2}\sigma_K^2\gamma\underline{\underline{1}}
    - \tfrac{1}{2}\sigma_c^2\underline{\underline{Q_S}} &= 0 \qquad &
    i \underline{\underline{\hat{L}_S}}
    - \tfrac{1}{2}\sigma_m^2\underline{\underline{1}}
    - \tfrac{1}{2}\sigma_g^2\underline{\underline{Q_R}} &= 0 \\
    i\gamma\underline{\hat{M}_R} - i\mu\underline{\lambda_S} &= 0 \qquad &
    i\underline{\hat{M}_S} + i\mu\underline{\lambda_R} &= 0 \\
    i\gamma\underline{\hat{\lambda}_R}
    - iK\gamma\underline{1} + i\mu\underline{M_S} &= 0 \qquad &
    i\underline{\hat{\lambda}_S} + im\underline{1}
    - i\mu\underline{M_R} &= 0 \,.
\end{align}

Similarly, extremising with respect to $\hat{\theta}$ leads to:

\begin{align}
    \underline{M_R} &= \left\langle \frac{1}{M}\underline{R}\cdot 1
    \right\rangle_{\Omega} \qquad &
    \underline{M_S} &= \left\langle \frac{1}{S}\underline{S}\cdot 1
    \right\rangle_{\Omega} \\
    \underline{\underline{Q_R}} &= \left\langle
    \frac{1}{M}\underline{R}\cdot\underline{R}\right\rangle_{\Omega}
    \qquad &
    \underline{\underline{Q_S}} &= \left\langle
    \frac{1}{S}\underline{S}\cdot\underline{S}\right\rangle_{\Omega} \\
    \underline{\underline{K_R}} &= \left\langle
    \frac{1}{M}\underline{R}\cdot\underline{\hat{R}}\right\rangle_{\Omega}
    \qquad &
    \underline{\underline{K_S}} &= \left\langle
    \frac{1}{S}\underline{S}\cdot\underline{\hat{S}}\right\rangle_{\Omega}\\
    \underline{\underline{L_R}} &= \left\langle
    \frac{1}{M}\underline{\hat{R}}\cdot\underline{\hat{R}}
    \right\rangle_{\Omega} \qquad &
    \underline{\underline{L_S}} &= \left\langle
    \frac{1}{S}\underline{\hat{S}}\cdot\underline{\hat{S}}
    \right\rangle_{\Omega} \\
    \underline{\lambda_R} &= \left\langle
    \frac{1}{M}\underline{\hat{R}}\cdot 1\right\rangle_{\Omega} \qquad &
    \underline{\lambda_S} &= \left\langle
    \frac{1}{S}\underline{\hat{S}}\cdot 1\right\rangle_{\Omega} \,.
\end{align}

where the average $\left\langle \left( \cdots \right) \right\rangle_{\Omega}$ is defined as 

\begin{equation}
\begin{split}
    \left\langle ( \cdots ) \right\rangle_{\Omega} &= \frac{1}{Z_{\Omega}}  \int D\underline{R} D \underline{\hat{R}} D\underline{S} D \underline{\hat{S}} P_0 e^{i(\underline{\Psi \, \underline{S}} + \underline{\Phi} \, \underline{R})} e^{i\underline{\hat{R}}\left( \frac{\underline{\dot{R}}}{\underline{R}} -\left( \underline{h_R} - \underline{R} \right)\right)} e^{i\underline{\hat{S}}\left( \frac{\underline{\dot{S}}}{\underline{S}} - \underline{h_S} \right)} \\
    &\quad \times \exp \left( -i \underline{\underline{\hat{Q}_R}} \, \underline{R} \cdot \underline{R} -i \underline{\underline{\hat{K}_R}} \, \underline{R} \cdot \underline{\hat{R}} -i \underline{\underline{\hat{L}_R}} \, \underline{\hat{R}} \cdot \underline{\hat{R}} - i \underline{\hat{M_R}} \, \underline{R} \cdot 1 - i\underline{\hat{\lambda}_R} \, \underline{\hat{R}} \cdot 1 \right) \\
    &\quad \times \exp \left( -i \underline{\underline{\hat{Q}_S}} \, \underline{S} \cdot \underline{S} -i \underline{\underline{\hat{K}_S}} \, \underline{S} \cdot \underline{\hat{S}} -i \underline{\underline{\hat{L}_S}} \, \underline{\hat{S}} \cdot \underline{\hat{S}} - i \underline{\hat{M_S}} \, \underline{S} \cdot 1 - i\underline{\hat{\lambda}_S} \, \underline{\hat{S}} \cdot 1 \right) \\
    &\quad \times ( \cdots )
\end{split}
\end{equation}

$Z_{\Omega}$ being the normalization constant.

\subsection{Effective process}

Substituting the saddle-point values of the conjugate order parameters into $\langle\cdots\rangle_\Omega$ and setting $\underline{\Psi}=0$, $\underline{\Phi}=0$, the microscopic degrees of freedom decouple. Taking same perturbative field $\underline{h_R}$ for every resources and $\underline{h_S}$ for every species, the microscopic degrees of freedom become statistically identical. As detailed in ~\ref{app:typical}, the original many-body problem reduces to two coupled effective stochastic processes, describing the dynamics of a representative consumer and a representative resource, respectively. The influence of the surrounding community is encoded in a coloured noise and a retarded self-interaction term. The order parameters are then determined self-consistently through averages over these effective processes:
\begin{equation}
    \dot{R}(t) = R(t)\!\left( K - R(t) - \frac{\mu}{\gamma} M_S(t)
    - \frac{\Gamma}{\gamma}\sigma_c\sigma_g\!
    \int_0^t\! dt'\, G_S(t,t')R(t') + h_R(t) + \eta_R(t) \right)
\end{equation}
where the effective noise $\eta_R$ is now coloured, with zero mean and variance:
\begin{equation}
    \langle\eta_R(t)\rangle = 0\,,\quad
    \langle\eta_R(t)\,\eta_R(t')\rangle =
    \sigma_K^2 + \frac{\sigma_c^2}{\gamma}\,Q_S(t,t')
\end{equation}
and similarly for the species dynamics:
\begin{equation}
    \dot{S}(t) = S(t)\!\left( \mu M_R(t) - \Gamma\sigma_c\sigma_g\!
    \int_0^t\! dt'\, G_R(t,t')S(t') - m + h_S(t) + \eta_S(t) \right)
\end{equation}
with noise contribution:
\begin{equation}
    \langle\eta_S(t)\rangle = 0\,,\quad
    \langle\eta_S(t)\,\eta_S(t')\rangle =
    \sigma_m^2 + \sigma_g^2\,Q_R(t,t') \ .
\end{equation}
We can therefore identify two set of equations:
\begin{equation}
    M_R(t) = \langle R(t)\rangle\,,\quad
    Q_R(t,t') = \langle R(t)R(t')\rangle\,,\quad
    G_R(t,t') = \frac{\partial}{\partial h_R(t')}\langle R(t)\rangle \ ,
\end{equation}

\begin{equation}
    M_S(t) = \langle S(t)\rangle\,,\quad
    Q_S(t,t') = \langle S(t)S(t')\rangle\,,\quad
    G_S(t,t') = \frac{\partial}{\partial h_S(t')}\langle S(t)\rangle \,.
\end{equation}

Note that the response functions are defined with respect to local perturbations $h_R$ and $h_S$, while keeping the statistical properties of the effective bath fixed.
\subsection{Stationary distributions in the single fixed point regime}

\begin{figure}[H]
    \centering
    \includegraphics[width=1\linewidth]{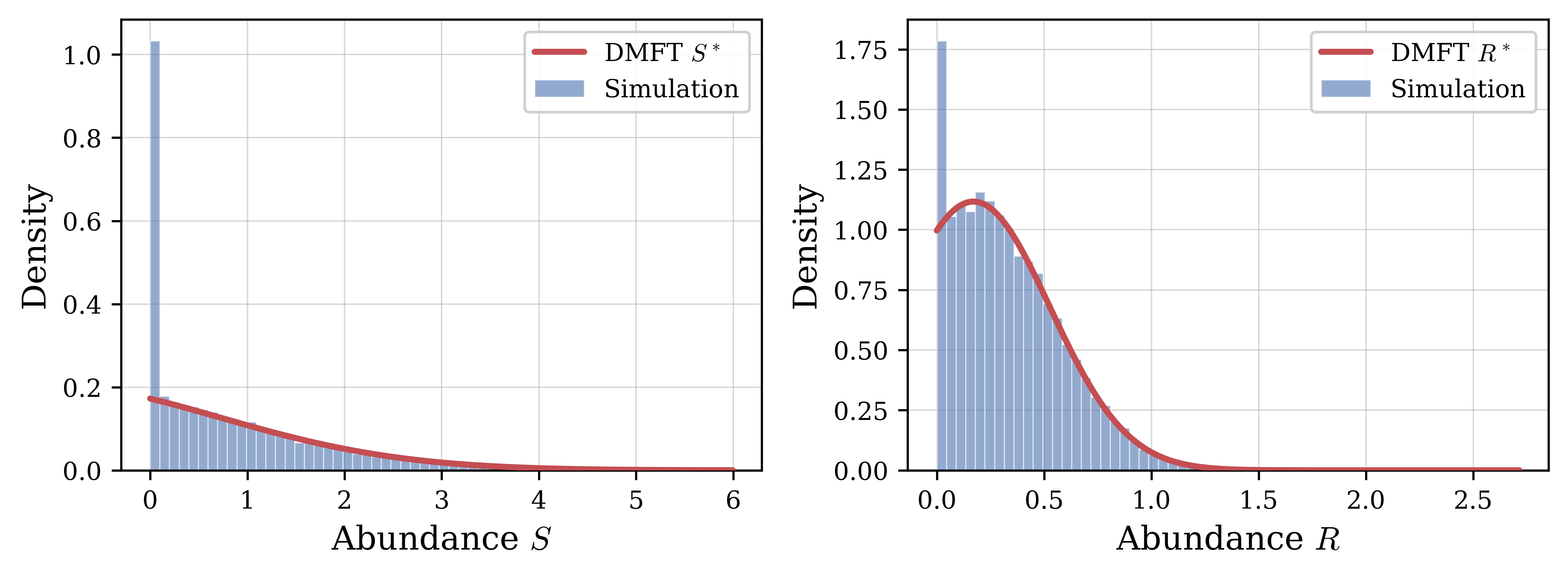}
    \caption{Abundance distributions for consumers (S) and resources (R). Comparison between numerical simulations (in light blue) and dynamical mean field theory (full red line). Parameters: $\mu=1$, $\sigma=1$, $K=1$, $\sigma_K=0.2$, $m=0.5$,
    $\sigma_m=0.2$.}
    \label{fig:abundance}
\end{figure}

A key output of the DMFT formalism is the probability distribution of
consumer and resource abundances at stationarity. In the thermodynamic limit, thanks to self-averaging, this probability distribution coincides with the empirical distribution across a single realisation of the process.
Assuming the dynamical system possesses a fixed point, the first and
second moments become time-independent,
\begin{align}
    M_R(t) &= \langle R(t)\rangle = M_R \qquad &
    M_S(t) &= \langle S(t)\rangle = M_S \\
    Q_R(t,t') &= \langle R(t)R(t')\rangle = q_R \qquad &
    Q_S(t,t') &= \langle S(t)S(t')\rangle = q_S \,,
\end{align}
and the response functions become stationary, $G(t,t')=G(|t-t'|)=G(\tau)$.
We can therefore define the integrated response functions:
\begin{align}
    \chi_R &= \int_0^{\infty} d\tau\, G_R(\tau) \qquad &
    \chi_S &= \int_0^{\infty} d\tau\, G_S(\tau) \,.
\end{align}
Setting $\dot{R}=0$ and $\dot{S}=0$, all
order parameters follow self-consistently. 
As a consequence, the fixed-point distribution
is characterised by the six following quantities $M_R,\,q_R,\,\chi_R,
\,M_S,\,q_S,\,\chi_S$:

\begin{align}
    M_R &= \frac{\sqrt{\sigma_K^2+\frac{\sigma_c^2}{\gamma}q_S}}
    {1+\frac{\Gamma}{\gamma}\sigma_c\sigma_g\chi_S}\,w_1(\Delta_R)
    \qquad &
    M_S &= \frac{\sqrt{\sigma_m^2+\sigma_g^2 q_R}}
    {\Gamma\sigma_c\sigma_g\chi_R}\,w_1(\Delta_S) \\
    q_R &= \frac{\sigma_K^2+\frac{\sigma_c^2}{\gamma}q_S}
    {\left(1+\frac{\Gamma}{\gamma}\sigma_c\sigma_g\chi_S\right)^2}
    \,w_2(\Delta_R)
    \qquad &
    q_S &= \frac{\sigma_m^2+\sigma_g^2 q_R}
    {\left(\Gamma\sigma_c\sigma_g\chi_R\right)^2}\,w_2(\Delta_S) \\
    \chi_R &= \frac{1}{1+\frac{\Gamma}{\gamma}\sigma_c\sigma_g\chi_S}
    \,w_0(\Delta_R)
    \qquad &
    \chi_S &= \frac{1}{\Gamma\sigma_c\sigma_g\chi_R}\,w_0(\Delta_S) \\
    \Delta_S &= \frac{\mu M_R-m}{\sqrt{\sigma_m^2+\sigma_g^2 q_R}}
    \qquad &
    \Delta_R &= \frac{K-\frac{\mu}{\gamma}M_S}
    {\sqrt{\sigma_K^2+\frac{\sigma_c^2}{\gamma}q_S}} \,,
\end{align}
where the functions $w_0$, $w_1$, $w_2$ are moments of the truncated Gaussian
distribution, defined explicitly in ~\ref{app:fixedpoint}. 
The fixed-point solution must be finite. A divergence occurs when
$\chi_R \to 0$: while $M_R$ and $q_R$ remain finite, $M_S \propto
1/\chi_R$, $q_S \propto 1/\chi_R^2$, and $\chi_S \propto 1/\chi_R$
all diverge. A self-consistent solution therefore requires $\chi_R > 0$,
which is equivalent to
\begin{equation}
\frac{S_a}{M_a} < 1
\end{equation}
where $S_a$ and $M_a$ denote the numbers of species and resources alive and evaluated 
at the fixed point.
This criterion is known as the competitive exclusion principle
\cite{gause2019, hardin1960competitive}. When it is satisfied, the
self-consistent equations can be solved numerically, as detailed in Section~\ref{sec:phase}. As outlined in Figure~\ref{fig:abundance}, the DMFT predictions are in
remarkable agreement with direct numerical simulations across the
full range of abundances. For logistic resource supply, the stationary distribution is a truncated Gaussian with a peak at zero abundance,
a direct consequence of the affine relationship between $R^*$, $S^*$ and the Gaussian disorder noise.

\subsection{Stability}

Stability of an ecological fixed point can be formalised in several
non-equivalent ways depending on the nature of the perturbation applied
to the system~\cite{mccann}; we refer the reader to Table~\ref{tab:stability}
for a comparison. Prior work on asymmetric consumer--resource models
has adopted a \textit{static} approach. Notably, Refs.~\cite{blumenthal2024phase,
rowland2025resource, rowland2026resource} select one species/resource, then  perturb the abundances of the others --- which play the role of a thermal bath --- by a random static shift and claim the fixed point is stable
if the variance of the resulting displacement remains bounded, what we
refer to as \textit{static demographical stability}. 

Here we take a complementary dynamical approach. Rather than
prescribing a given composition as in Ref.~\cite{hu2022emergent},
we start from the statistical properties of the interaction matrices and
derive the stability criterion for the community that is dynamically
selected. The surviving species and resources, their abundance
distribution, and the conditions under which the fixed point loses
stability are all determined self-consistently by the dynamics.

\subsubsection{Resilience to ongoing fluctuations}

First we show a general statement, that is, the fluctuating environmental stability is equivalent to the dynamical demographic stability (at linear order). Then we use this result to obtain a stability threshold. 

Consider the system at a fixed point $\mathbf{x}^*$, and subject to
a Gaussian white noise $\boldsymbol{\eta}(t)$ of amplitude $\epsilon \ll 1$:

\begin{equation}
    \frac{d\mathbf{x}}{dt} = \mathbf{D}(\mathbf{x})\,
    \bigl(\mathbf{g}(\mathbf{x}) + \mathbf{h} + \epsilon\,
    \boldsymbol{\eta}\bigr) + \boldsymbol{\lambda} \ .
\end{equation}
Here $\epsilon\boldsymbol{\eta}(t)$ models a fluctuating environment: the carrying capacities $K_\alpha$ and mortality rates $m_i$ vary stochastically in time with amplitude $\epsilon$. Therefore, to the first order in $\epsilon$,

\begin{equation}
    \frac{d\,\delta\mathbf{x}}{dt} = \mathbf{J}(\mathbf{x}^*)\,
    \delta\mathbf{x} + \epsilon\,\mathbf{D}(\mathbf{x}^*)\,
    \boldsymbol{\eta}
\end{equation}

so that

\begin{equation}
    \delta\mathbf{x}(t) = e^{\mathbf{J}t}\,\delta\mathbf{x}(0) +
    \epsilon\int_0^t e^{\mathbf{J}(t-s)}\,\mathbf{D}\,
    \boldsymbol{\eta}(s)\,ds \,.
\end{equation}

The quantity:
\begin{equation}
   \text{Tr} \left[\mathrm{Cov}\bigl[\delta\mathbf{x}(t)\bigr]  \right]=
    \epsilon^2\int_0^t \bigl\|e^{\mathbf{J}u}\mathbf{D}\bigr\|_F^2\,du
\end{equation}

Provided that \(\mathbf D\) is invertible, the total variance remains uniformly bounded in time if and only if all eigenvalues of the Jacobian have strictly negative real parts \footnote{For multiplicative perturbations, this equivalence holds within the subspace of surviving populations, while the stability of extinct populations must be assessed separately through their invasion growth rates.}.
Note that the condition of having one eigenvalue
with positive real part differs from the static environmental
stability criterion,
where instability is signalled by the vanishing behaviour of the determinant of the Jacobian, i.e. by a diverging susceptibility 
matrix $\boldsymbol{\chi} = -\mathbf{J}^{-1}\mathbf{D}$. For the MacArthur model, this signalled by $\chi_S \to +\infty$ when $S_a/M_a=1$. 
Although the corresponding instability thresholds have been shown to coincide in specific random generalised Lotka–Volterra models~\cite{stone, these_roy}, such an equivalence does not hold in general. In particular, they are distinct for the MacArthur model, as we verify below (see Table \ref{tab:stability}).

As the next step, we introduce fluctuating forces of order $\epsilon$ in the DMFT equations:

\begin{equation}
    \dot{R}(t) = R(t)\!\left( K - R(t) - \frac{\mu}{\gamma}M_S(t)
    - \frac{\Gamma}{\gamma}\sigma_c\sigma_g\!
    \int_0^t\! dt'\,G_S(t,t')R(t')
    + \eta_R(t) + \epsilon\,\xi_R(t) \right)
\end{equation}

\begin{equation}
    \dot{S}(t) = S(t)\!\left(\mu M_R(t)
    - \Gamma\sigma_c\sigma_g\!
    \int_0^t\! dt'\,G_R(t,t')S(t') - m + \eta_S(t)
    + \epsilon\,\xi_S(t)\right)
\end{equation}

where $\xi_R$ and $\xi_S$ are independent white noise processes. We ask
whether the typical deviation from equilibrium remains bounded. Taking
the temporal Fourier transform of the DMFT equations linearized near the
fixed point and using the self-consistency relations together with the
stationary property of the process, we obtain (see \ref{app:stability_logistic})

\begin{equation}
    \left\langle |\tilde{r}(0)|^2 \right\rangle
    = \phi_R\,\frac{\frac{\sigma_c^2}{\gamma}
    \langle|\tilde{s}(0)|^2\rangle + 1}
    {\left(1+\frac{\Gamma}{\gamma}\sigma_c\sigma_g\chi_S\right)^2}
\end{equation}

\begin{equation}
    \left\langle |\tilde{s}(0)|^2 \right\rangle
    = \phi_S\,\frac{\sigma_g^2\langle|\tilde{r}(0)|^2\rangle + 1}
    {\left(\Gamma\sigma_c\sigma_g\chi_R\right)^2} \,.
\end{equation}

We first focus on the zero-frequency component of the response, whose divergence signals the onset of a collective instability. Substituting the self-consistency equations for the order parameters yields the condition $ \frac{S_a}{M_a} < \Gamma^2$,
where $S_a$ and $M_a$ denote the numbers of surviving consumers and non-depleted resources, respectively. The use of a fluctuating perturbation, rather than a one-off displacement, allows us to characterise the spectral properties of the response within the stationary regime through the Wiener--Khinchin theorem. Although the above criterion is derived in the zero-frequency limit, the numerical results presented below indicate that it accurately captures the loss of fixed-point stability in the parameter regimes explored here. The resulting threshold coincides with those previously obtained within alternative stability frameworks. Table~\ref{tab:stability} summarises the different stability criteria.

\begin{table}[H]
\centering
\caption{Stability concepts}
\begin{tabular}{|p{5cm}|p{8cm}|p{2.9cm}|p{1.8cm}|}
\hline
\textbf{Concept} & \textbf{Perturbation} & \textbf{Stability criterion} & \textbf{Threshold} (MacArthur) \\
\hline
Static demographic stability & Static random  $\epsilon\,
    \boldsymbol{\eta}$ in  $\boldsymbol{\epsilon}$ in $0 = x_0^*\,
    \bigl(g_0(\mathbf{x}^* + \epsilon \, \boldsymbol{\eta}) + h_0 \bigr) + \lambda_0 \,. $ & $ \left\langle  \left( \delta \, x_0  \right)^2 \right\rangle < \infty$ & $\frac{S_a}{M_a} < \Gamma^2$ \\
\hline
Static environmental stability & Static environmental $\boldsymbol{\epsilon}$ in $\mathbf{0} = \mathbf{D}(\mathbf{x}^*)\,
    \bigl(\mathbf{g}(\mathbf{x}^*) + \mathbf{h} + \boldsymbol{\epsilon}\bigr) + \boldsymbol{\lambda} \,. $ & $\left( \delta \mathbf{x}^* \right)^2 < \infty$ & $\frac{S_a}{M_a} < 1$ \\
\hline
Fluctuating environmental stability & Fluctuating zero-mean environmental $\epsilon\,
    \boldsymbol{\eta}(t)$ in $\frac{d\mathbf{x}}{dt} = \mathbf{D}(\mathbf{x})\,
    \bigl(\mathbf{g}(\mathbf{x}) + \mathbf{h} + \epsilon\,
    \boldsymbol{\eta}(t)\bigr) + \boldsymbol{\lambda} \,.$ & $\forall t,  \left( \delta \mathbf{x}(t) \right)^2 < \infty $ & $\frac{S_a}{M_a} < \Gamma^2$ \\
\hline
Dynamical demographic stability & Initial demographic pertubation $\boldsymbol{\epsilon}$ in $\frac{d\mathbf{x}}{dt} = \mathbf{D}(\mathbf{x})\,
    \bigl(\mathbf{g}(\mathbf{x}) + \mathbf{h} \bigr) + \boldsymbol{\lambda} + \delta (t) \, \boldsymbol{\epsilon} \,.$ & $\lim_{t \to \infty}\delta \mathbf{x}(t) = 0$ & $\frac{S_a}{M_a} < \Gamma^2$ \\
\hline
\end{tabular}
\label{tab:stability}
\end{table}

\subsection{General stability criterion}

The stability threshold derived above holds for logistic resource supply, which is the most widely studied case. For arbitrary supply functions, the criterion can be generalised: Ref.~\cite{rowland2026resource} established
a common formula covering logistic and chemostat supplies, and here we
extend this result to any analytical form of $f_\alpha(R_\alpha)$
(see also ~\ref{app:stability_general}).

\[
\boxed{
\frac{S_a}{M_a} < \Gamma^2\,\mathcal{A}\ , \hspace{0.7cm} \quad
\mathcal{A} = \frac{\left|\left\langle\dfrac{dR^*}{dh}
\right\rangle_{R^*\neq 0}\right|^2}
{\left\langle\left|\dfrac{dR^*}{dh}\right|^2\right\rangle_{R^*\neq 0}} =  \frac{\left\langle \chi_{\alpha} \right\rangle_a^2}{\left\langle \chi_{\alpha}^2 \right\rangle_a}
} 
\]
where $\chi_{\alpha}$ is the local susceptibility of the (present) resource. 
The factor $\mathcal{A}$ is a Cauchy--Schwarz ratio satisfying
$0 < \mathcal{A} \leq 1$; it quantifies how the heterogeneity of the
resource response modifies the stability threshold. For logistic resource
growth one has $\mathcal{A}=1$, recovering the previous result.  If we define $\mu_{\chi}$ and $\sigma_{\chi}$ the mean and the standard deviation of $\chi_{\alpha}$ we end up with:

\begin{equation}
    \mathcal{A} = \frac{1}{1 + \left( \frac{\sigma_{\chi}}{\mu_{\chi}} \right)^2}
\end{equation}

The destabilizing effect of the heterogeneity of the local susceptibilities appears explicitly, as increasing $\sigma_\chi$ reduces the Cauchy-Schwartz factor $\mathcal{A}$.  

Both $S_a/M_a$ and $\mathcal{A}$ are determined by the same set of
statistical parameters $\mu$, $\sigma_g$, $\sigma_c$, \ldots, so they
are not independent quantities. Nevertheless, $\mathcal{A}$ carries
information about the \emph{heterogeneity} of the resource response that
$S_a/M_a$ alone does not capture. When all resources respond similarly
to perturbations, $\chi_\alpha$ is nearly uniform across the community
and $\mathcal{A} \simeq 1$, recovering the logistic threshold. When
instead the resource responses are broadly distributed --- some resources
being highly sensitive while others remain almost unchanged --- $\mathcal{A}$
drops below 1 and the community is soon destabilised.

The local susceptibility of a resource may be re-expressed through:
\begin{equation}
    \chi_{\alpha}^a = \frac{\chi_R^a}{\frac{S_a}{M_a} - \chi_R^a \frac{d a_{\alpha}}{d R_{\alpha}}}
\label{eq:chi_alpha_a}
\end{equation}
where $a_{\alpha}(R_{\alpha})$ is the self per-capita growth rate $
    a_{\alpha} = \frac{f_{\alpha}}{R_{\alpha}}$ and $\chi_R^a$ is the average of the local susceptibility over still available resources.

\begin{table}[h]
\centering
\caption{Expressions for $d=-\frac{da}{dR}$ according to the model and the form of $f(R)$. The index $\alpha$ is implicit.}
\begin{tabular}{lll}
\toprule
\textbf{Model} & \textbf{Expression for $f(R)$} & \textbf{Expression for $d$} \\
\midrule
Logistic & $f(R) = gR(K-R)$ & $d = g$ \\
Sublinear & $f(R) = gR^k(K-R)$ & $d = -gR^{k-2}((k-1)K-kR)$ \\
Chemostat & $f(R) = l(K-R)$ & $d = \dfrac{lK}{R^2}$ \\
Constant Resource Supply & $f(R) = J$ & $d = \dfrac{J}{R^2}$ \\
\bottomrule
\end{tabular}
\label{tab:d_expressions}
\end{table}

The disorder in the $\chi_\alpha$ may arise either from intrinsic variability in the resource growth coefficients or from interaction-induced heterogeneity in resource abundances, even in the absence of disorder in the growth coefficients themselves.

\section{Phase diagrams}
\label{sec:phase}

To determine the phase diagram, we solve the DMFT stationary equations
numerically. These form a closed system whose dimensionality is reduced
by expressing all order parameters in terms of $(\Delta_R, \Delta_S)$
alone. We fix the parameters $\mu$, $K$, $\sigma_K$, $m$, $\sigma_m$,
set $\sigma_c = \sigma_g = \sigma$, and for each pair $(\Gamma, \sigma)$
solve the DMFT fixed-point equations using Powell's hybrid method as
implemented in the Python SciPy module, an improved Newton-type solver.

\begin{equation}
    \chi_R\!\left(\Delta_R, \Delta_S\right) =
    w_0(\Delta_R) - \frac{1}{\gamma}\,w_0(\Delta_S) \ , \hspace{2cm}
    \chi_S\!\left(\Delta_R, \Delta_S\right) =
    \frac{1}{\Gamma\sigma_c\sigma_g}\,
    \frac{w_0(\Delta_S)}{\chi_R(\Delta_R,\Delta_S)}
\end{equation}

\begin{equation}
    q_R\!\left(\Delta_R, \Delta_S\right) = \frac{a+bc}{1-bd} \ , \hspace{2cm}
    q_S\!\left(\Delta_R, \Delta_S\right) = \frac{c+da}{1-db}
\end{equation}

where

\begin{align}
    a &= \frac{\sigma_K^2\,w_2(\Delta_R)}
    {\left(1+\frac{\Gamma}{\gamma}\sigma_c\sigma_g\chi_S\right)^2}\,,\quad
    b = \frac{\frac{\sigma_c^2}{\gamma}w_2(\Delta_R)}
    {\left(1+\frac{\Gamma}{\gamma}\sigma_c\sigma_g\chi_S\right)^2} \\
    c &= \frac{\sigma_m^2\,w_2(\Delta_S)}
    {(\Gamma\sigma_c\sigma_g\chi_R)^2}\,,\quad
    d = \frac{\sigma_g^2\,w_2(\Delta_S)}
    {(\Gamma\sigma_c\sigma_g\chi_R)^2} \ .
\end{align}
These equations admit a closure by:
\begin{equation}
    \Delta_S = \frac{\mu M_R - m}{\sqrt{\sigma_m^2+\sigma_g^2 q_R}}\,,
    \qquad
    \Delta_R = \frac{K-\frac{\mu}{\gamma}M_S}
    {\sqrt{\sigma_K^2+\frac{\sigma_c^2}{\gamma}q_S}} \ .
\end{equation}
For each pair $(\Gamma,\sigma)$, we determine
whether the self-consistency equations have a solution (existence
boundary) and, within the region of existence, whether the solution
satisfies the stability condition $S_a/M_a < \Gamma^2$.
\begin{figure}[H]
    \center
    \includegraphics[width=0.83\linewidth]{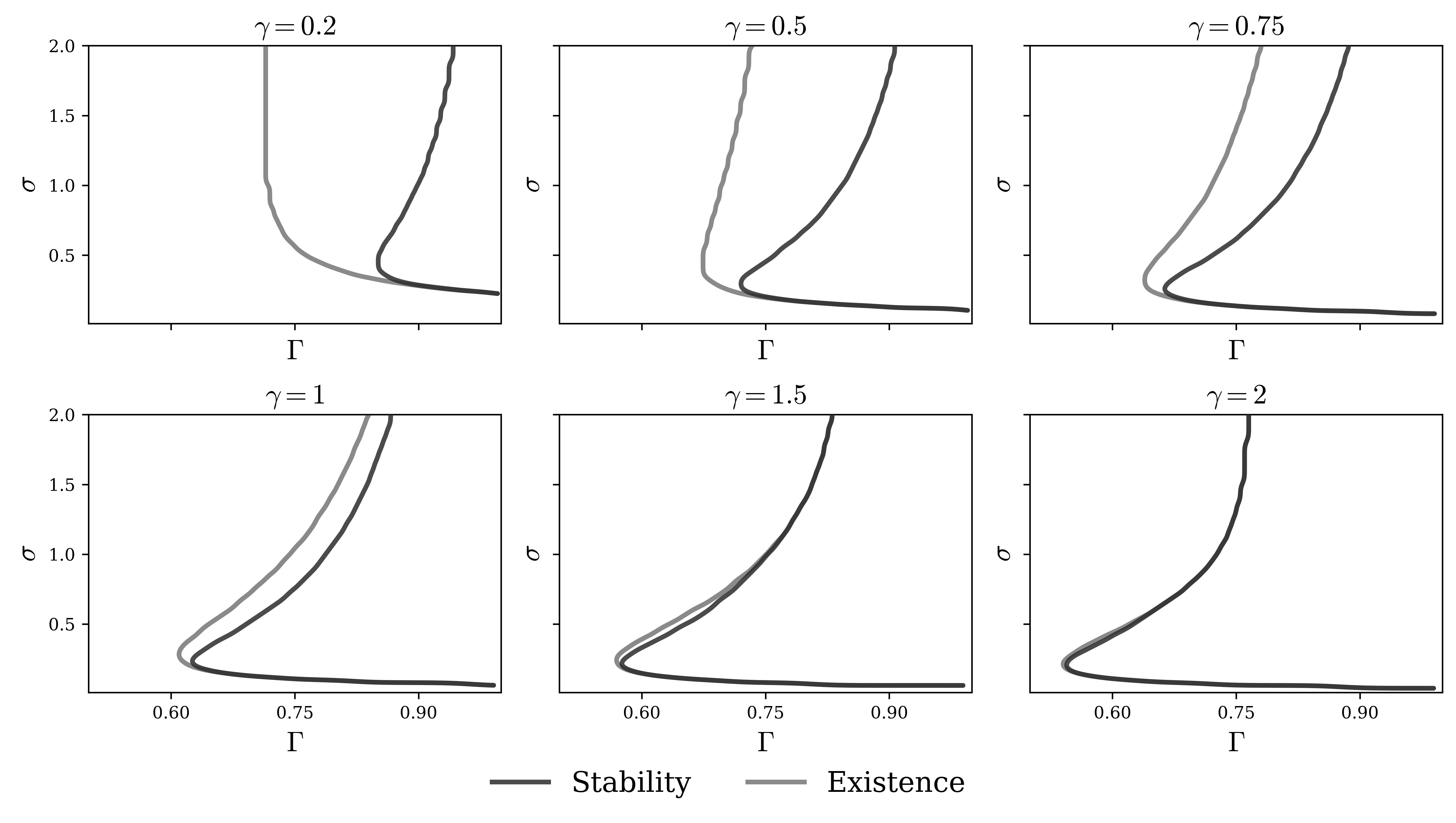}
    \caption{DMFT phase diagram for different $\gamma$ values. Parameters: $\mu=1$, $\sigma=1.5$, $K=1$, $\sigma_K=0.2$, $m=0.5$,
    $\sigma_m=0.2$.}
    \label{fig:diag_phase_gamma}
\end{figure}

\begin{figure}[H]
    \center
    \includegraphics[width=0.83\linewidth]{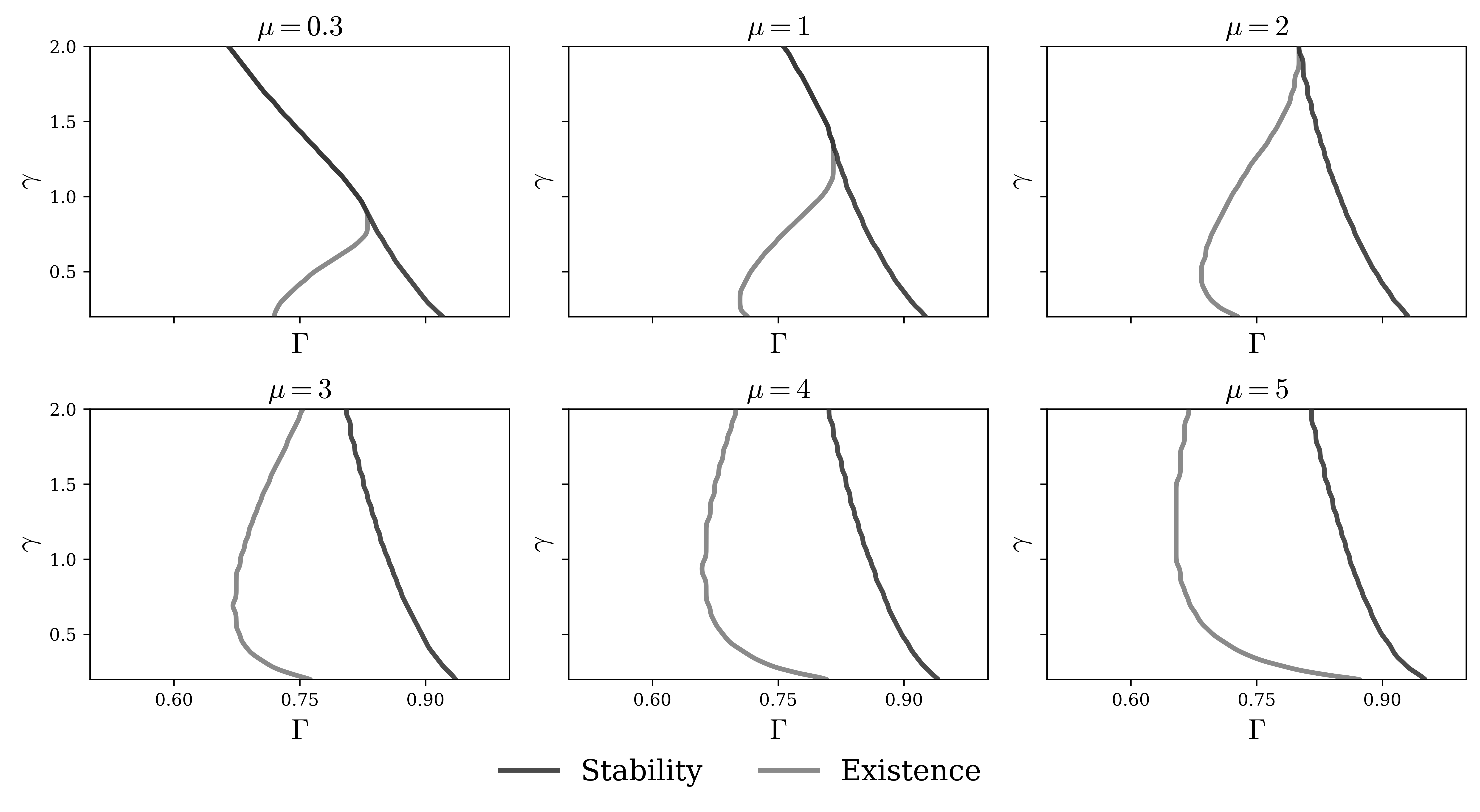}
    \caption{DMFT phase diagram for different $\mu$ values. Parameters: $\gamma=1.5$, $\sigma=1.5$, $K=1$, $\sigma_K=0.2$, $m=0.5$,
    $\sigma_m=0.2$.}
    \label{fig:diag_phase_mu}
\end{figure}

The interplay between existence and stability is governed by four
parameters: $\Gamma$, $\sigma$, $\mu$, and $\gamma$. To gain insight
into their respective roles, we first construct the phase diagram
in the $(\Gamma,\sigma)$ plane for different values of $\gamma$
(Fig.~\ref{fig:diag_phase_gamma}) by solving the DMFT equations.
We then explore the $(\Gamma,\gamma)$ plane at fixed $\sigma$
and for different values of $\mu$ (Fig.~\ref{fig:diag_phase_mu}).

In both representations, the DMFT analysis reveals three distinct
regimes: a stable fixed-point regime, an unstable fixed-point regime,
and a regime in which no fixed point exists.
The first two are separated by the stability boundary
$S_a/M_a = \Gamma^2$, while the latter two are separated by
the existence boundary $S_a/M_a = 1$.
Beyond a critical value of $\gamma$, the two boundaries merge,
leading to the disappearance of the intermediate regime
characterised by unstable fixed points.
When all three regimes coexist in the phase diagram, the effects
of $\mu$ and $\gamma$ on the resulting phase boundaries can be
summarised as follows:
\begin{itemize}
\item Higher mean interaction strength (larger $\mu$) narrows the
stable domain while extending the unstable fixed-point domain.
\item A smaller consumer-to-resource ratio (smaller $\gamma$) has
the same qualitative effect on both boundaries.
\end{itemize}

From an ecological perspective, it is particularly noteworthy that
the very mechanisms that undermine fixed-point stability may
enhance species persistence by extending the unstable fixed-point
domain. Indeed, while the absence of a fixed point is associated
with the unbounded growth of a few species and the extinction
of most others, the unstable fixed-point domain encompasses a
chaotic regime in which species can persist despite sustained
temporal fluctuations in their abundances.
As highlighted in several studies
~\cite{ros1, ros2, fournier2026nonreciprocal, rosLectureNotes,
fyodorov2016, fyodorov2016topology}, the emergence of chaos
in high-dimensional disordered systems is intimately connected
to the presence of unstable fixed points.
These observations offer a complementary perspective on the
long-standing diversity--stability debate \cite{hatton2024diversity}.
Since May's pioneering work~\cite{may}, theoretical studies
have often emphasised the destabilising role of increasing
ecological complexity. Yet, natural ecosystems can sustain a
remarkably large number of species competing for a limited
set of resources, as epitomised by the celebrated paradox
of the plankton.
Our results are consistent with the central idea put forward
by Chesson and Huntley~\cite{chesson}, namely that temporal
fluctuations can promote species coexistence.

\subsubsection{Direct simulations}

\begin{figure}[H]
    \centering
    \begin{subfigure}{0.32\textwidth}
        \centering
        \includegraphics[width=\linewidth]{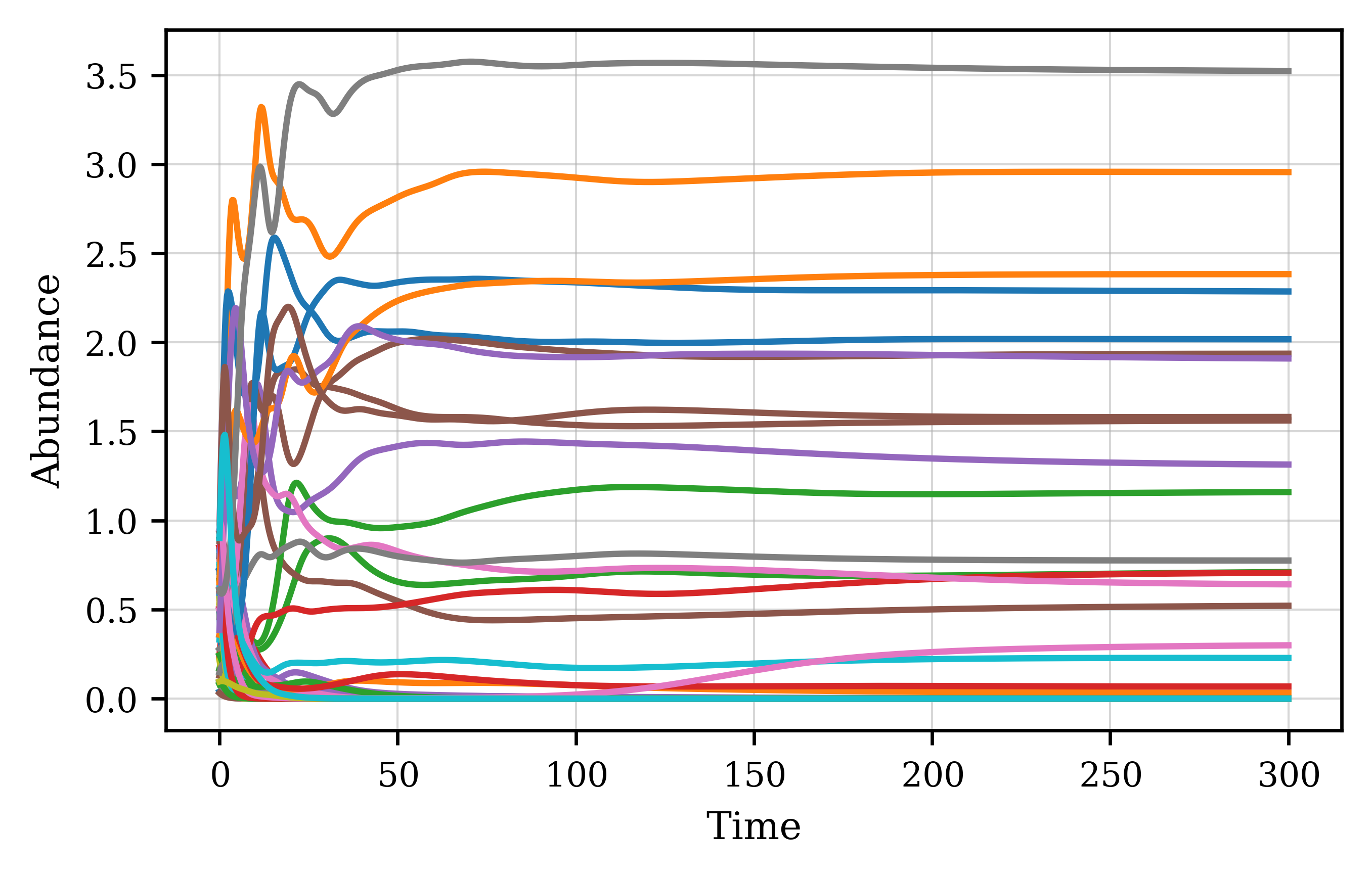}
        \caption{$\Gamma=0.90$, $\sigma=1.00$: convergence.}
        \label{fig:conv}
    \end{subfigure}
    \hfill
    \begin{subfigure}{0.32\textwidth}
        \centering
      \includegraphics[width=\linewidth]{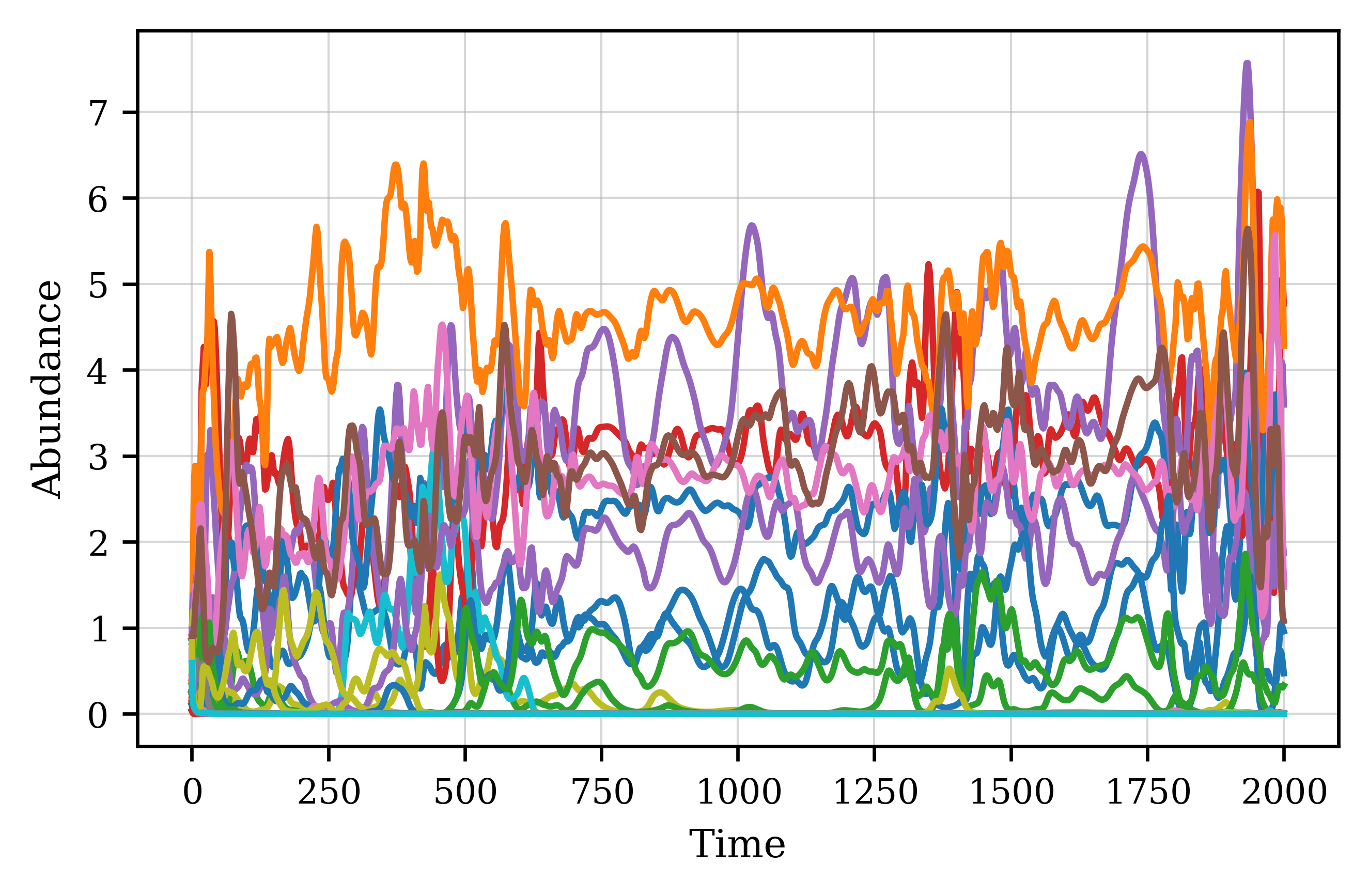}
        \caption{$\Gamma=0.75$, $\sigma=1.00$: chaos.}
        \label{fig:chaos}
    \end{subfigure}
    \hfill
    \begin{subfigure}{0.32\textwidth}
        \centering
  \includegraphics[width=\linewidth]{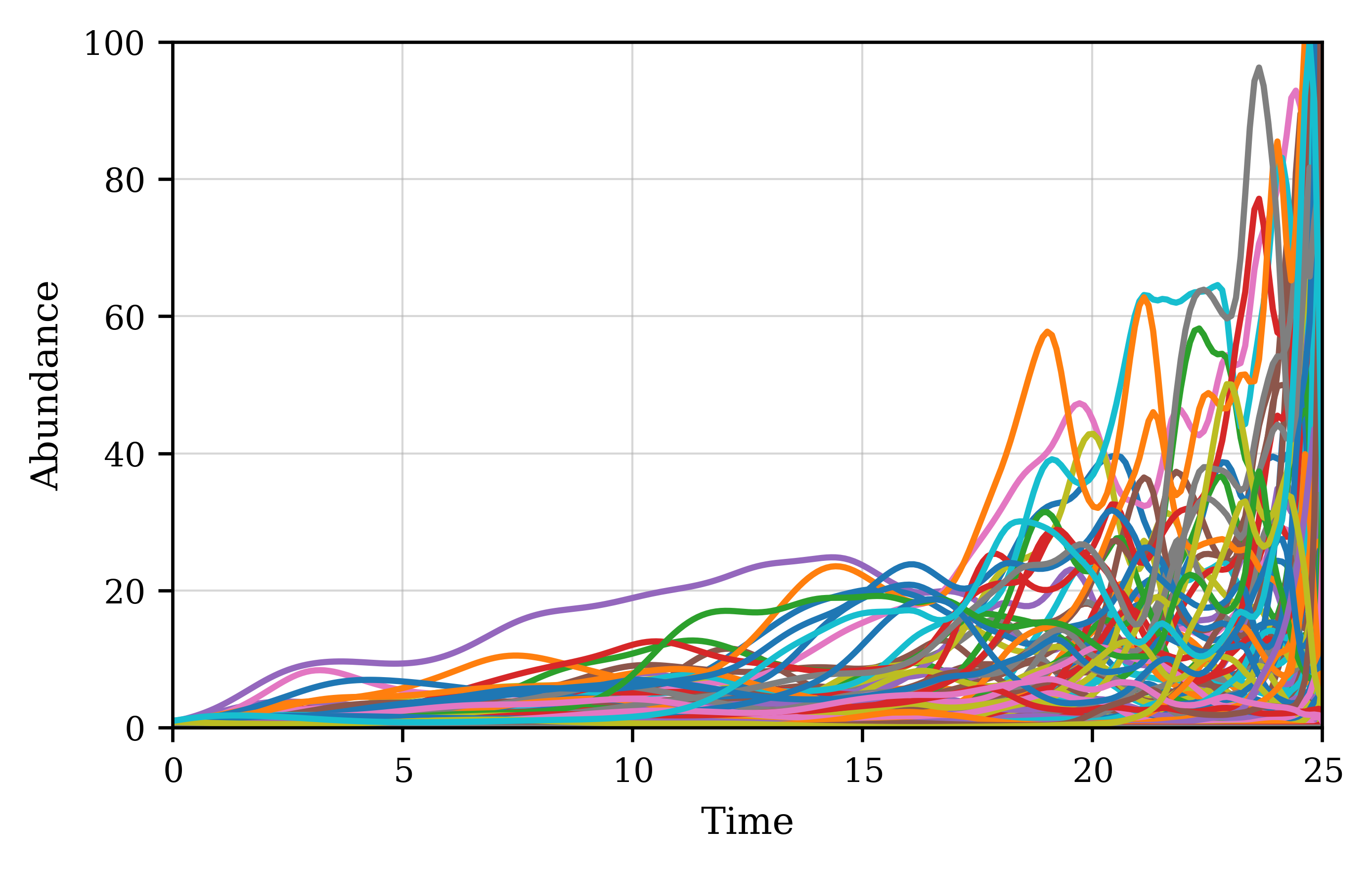}
        \caption{$\Gamma=0.70$, $\sigma=1.00$: divergence.}
        \label{fig:div}
    \end{subfigure}
    \caption{Population trajectories illustrating the three dynamical
    regimes: (a) convergence to a fixed point, (b) chaotic oscillations,
    (c) divergence. Parameters: $\mu=1$, $K=1$, $\sigma_K=0.2$,
    $m=0.5$, $\sigma_m=0.2$, $\gamma=0.6$.}
    \label{fig:trajectories}
\end{figure}

\begin{figure}[H]
    \centering
    \begin{subfigure}{0.497\textwidth}
        \centering
        \includegraphics[width=\linewidth]{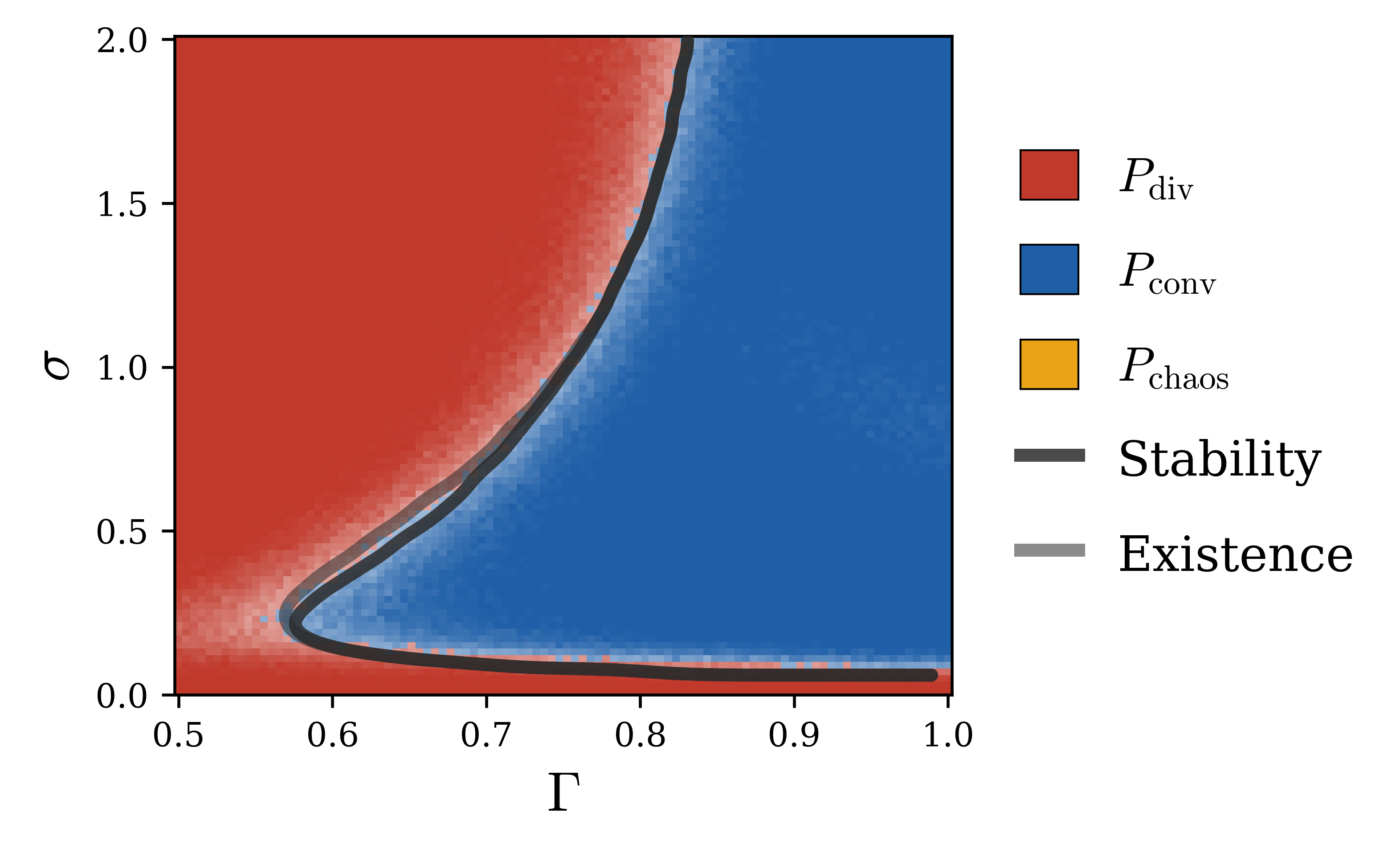}
        \caption{$\gamma = 1.5$}
        \label{fig:phase_diag1}
    \end{subfigure}
    \hfill
    \begin{subfigure}{0.497\textwidth}
        \centering
        \includegraphics[width=\linewidth]{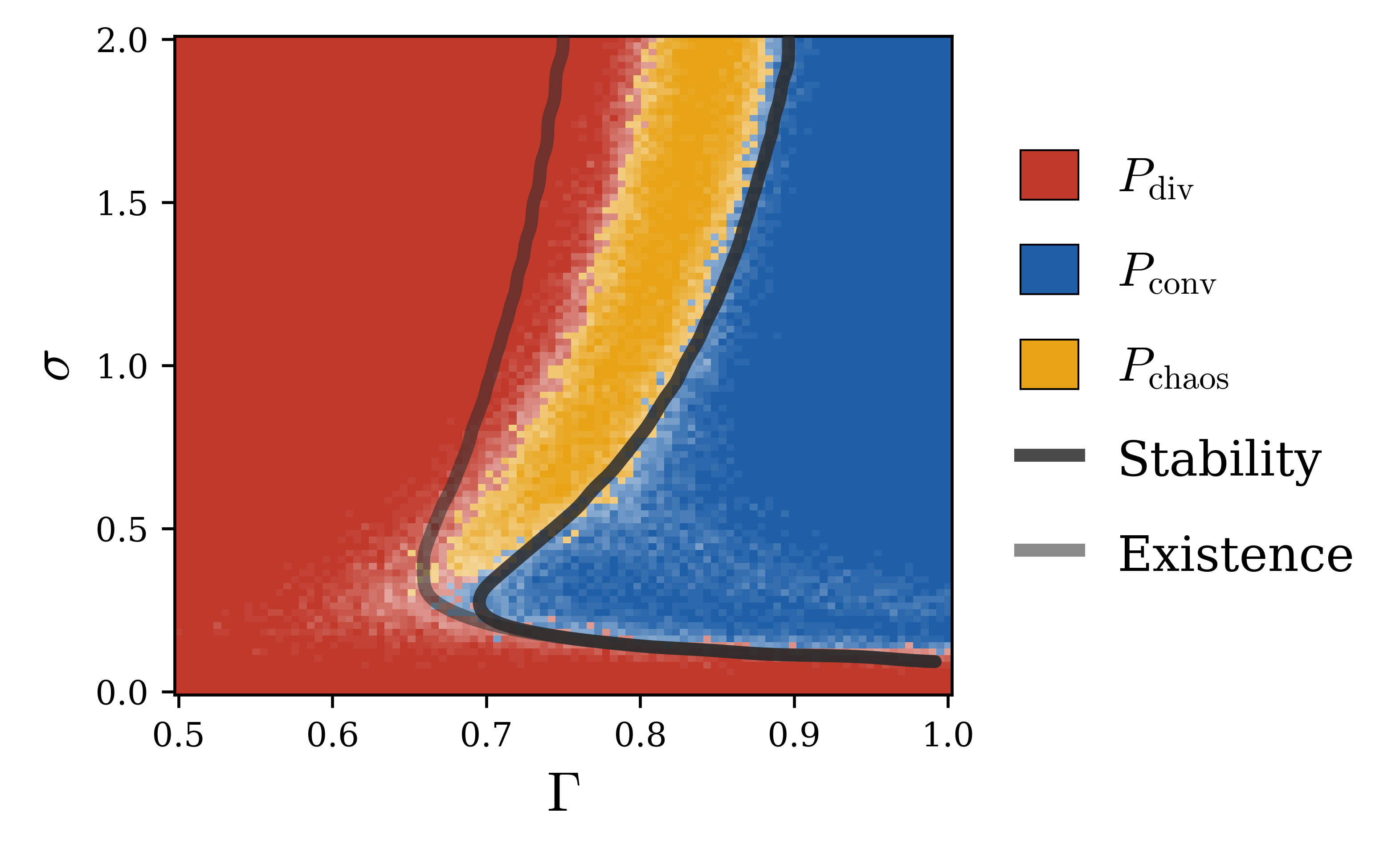}
        \caption{$\gamma = 0.6$}
        \label{fig:phase_diag2}
    \end{subfigure}
    \caption{Phase diagrams in the logistic growth case. The hue indicates the most likely behaviour
    (convergence, chaos, divergence) and the intensity its probability.
    Dark lines are the DMFT boundaries for fixed-point existence and
    stability. Parameters: $\mu=1$, $K=1$, $\sigma_K=0.2$, $m=0.5$,
    $\sigma_m=0.2$.}
    \label{fig:phase_diag}
\end{figure}

In parallel, for each pair $(\Gamma,\sigma)$ we draw the model parameters
$G$, $C$, \ldots and initial conditions at random (uniform law between 0 and 1) several times and
numerically solve the differential system using a fourth-order Runge--Kutta
method with adaptive time steps. Three typical behaviours are observed: i) convergence to a unique,
globally stable fixed point; ii) chaotic oscillations; iii) divergence.
Running several trajectories allows us to estimate the probability of each
behaviour. A very small immigration rate is included to ensure numerical stability; in particular it avoids numerical divergences in the chaotic regime. The resulting analysis is shown in Fig.~\ref{fig:trajectories} and
Fig.~\ref{fig:phase_diag}. Each point in the $(\Gamma,\sigma)$ plane is colour-coded according
to the most probable dynamical behaviour: convergence (blue), chaos
(orange), or divergence (red), where the heatmap is proportional to the corresponding probability. The theoretical existence and
stability boundaries from DMFT are superimposed as dark lines.

In the fully reciprocal limit of the classical MacArthur model
($G=C$, $\Gamma=1$), the effective species dynamics obtained
by integrating out the resources at equilibrium admits a
Lyapunov function, ensuring convergence to a unique globally
stable fixed point~\cite{tikhonov2017collective, marsland2020, marsland2020minimal}.
This global stability property extends to the full consumer--resource
dynamics, provided that the interaction coefficients $G_{i\alpha}$
and the mortality rates $m_i$ are positive.

When $\Gamma$
decreases below 1, the Lyapunov structure is lost and the asymmetry
between consumption and growth opens the way to persistent
oscillations and eventually to divergence. Nevertheless, for any
$\Gamma < 1$, the stable fixed point --- when it exists --- remains
unique and globally stable. Divergence becomes possible because
quenched disorder can drive some interaction coefficients negative,
creating positive feedback loops between a subset of species and
resources that grow indefinitely, while the remaining ones go extinct.

\begin{figure}[H]
    \centering
    \includegraphics[width=0.6\linewidth]{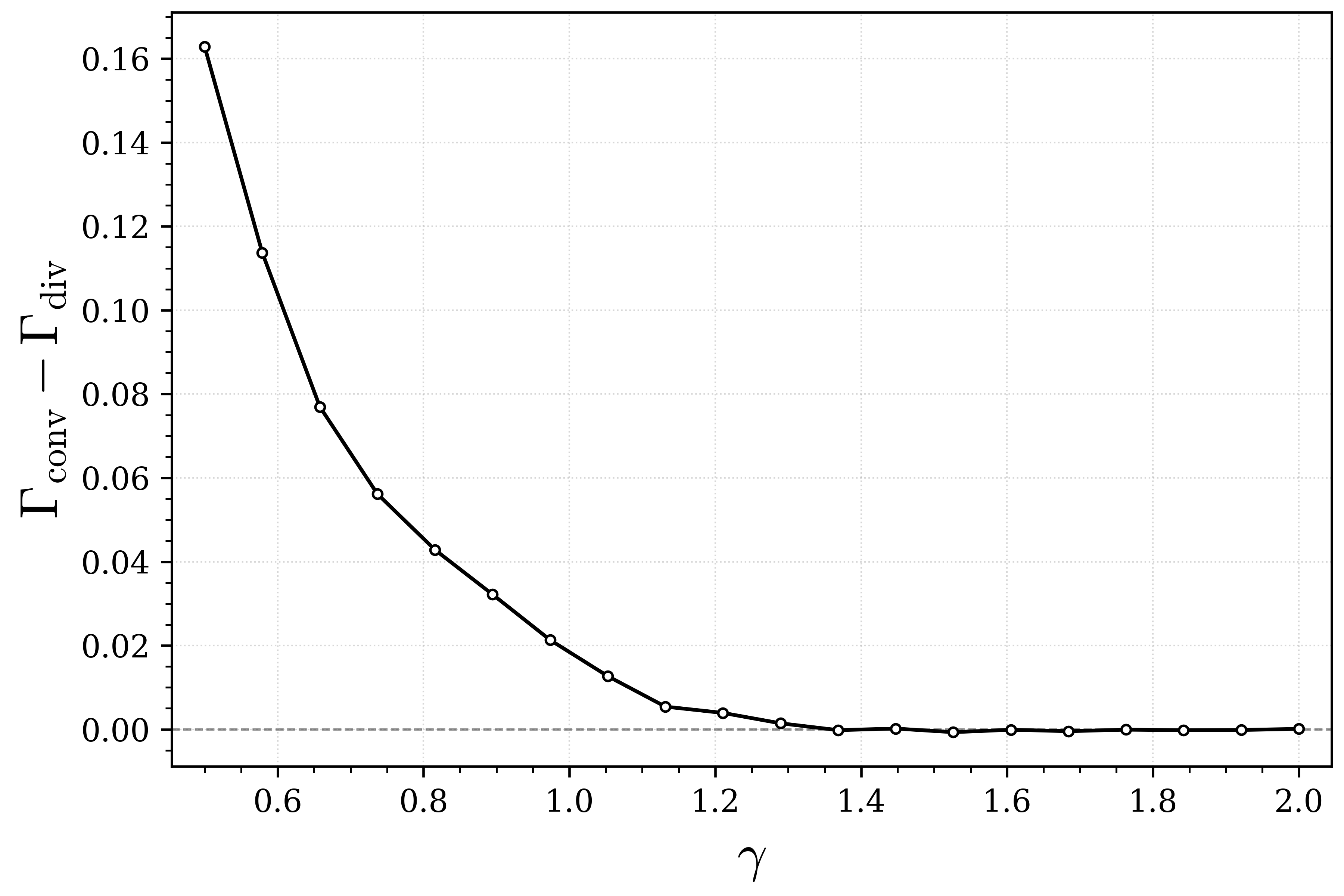}
    \caption{Size of the chaotic phase as a function of $\gamma$. Parameters: $\mu=1$, $\sigma=1.5$, $K=1$, $\sigma_K=0.2$, $m=0.5$,
    $\sigma_m=0.2$.}
    \label{fig:chaos_size}
\end{figure}

The phase diagrams for $\gamma=1.5$ and $\gamma=0.6$ are shown in Fig.~\ref{fig:phase_diag}. In both cases, the phase boundaries predicted by DMFT are in good agreement with those obtained from direct numerical simulations. To further quantify the influence of the relative dimensionality of the consumer and resource pools on the emergence of chaos, we report in Fig.~\ref{fig:chaos_size} the numerically estimated extent of the chaotic phase as a function of $\gamma$. Consistent with the results presented in Figs.~\ref{fig:diag_phase_gamma}--\ref{fig:diag_phase_mu}, a chaotic phase emerges only below a threshold value of $\gamma$.

One may notice that the existence boundary does not seem to coincide with the transition from chaotic to divergent behaviour in Fig. \ref{fig:phase_diag2}. This is explained by the fact that the existence of unstable fixed points is not a sufficient ingredient to observe chaos. As described in several works ~\cite{ros1, ros2, fournier2026nonreciprocal, rosLectureNotes, fyodorov2016, fyodorov2016topology}, the presence of chaos is linked to an exponential number of unstable fixed points. This means that the unstable fixed point domain contains the chaotic phase, but this one may be smaller. 
A promising route to probe the chaos-to-divergence boundary analytically would be to compute the \emph{complexity} (or \emph{configurational entropy}) $\Sigma$ of the non-reciprocal MacArthur model --- defined as the mean logarithm of the number of fixed points --- and identify the transition with the condition $\Sigma = 0$.

\subsubsection{Finite-size effects}

\begin{figure}[H]
    \centering
    \begin{subfigure}{0.47\textwidth}
        \centering
        \includegraphics[width=\linewidth]{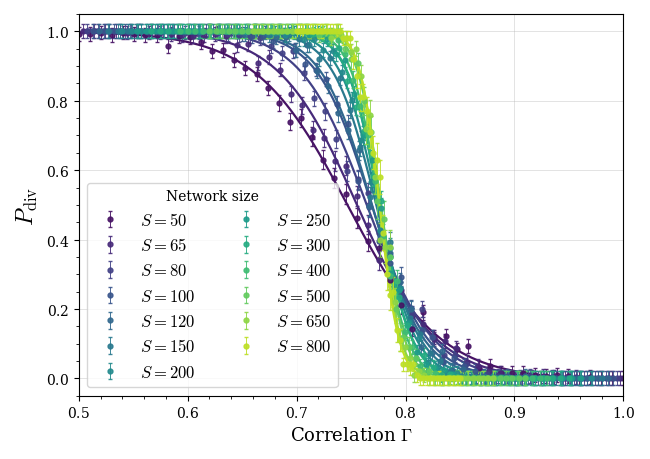}
        \caption{Probability of divergence vs.\ $\Gamma$.}
        \label{fig:prob_div}
    \end{subfigure}
    \hfill
    \begin{subfigure}{0.47\textwidth}
        \centering
        \includegraphics[width=\linewidth]{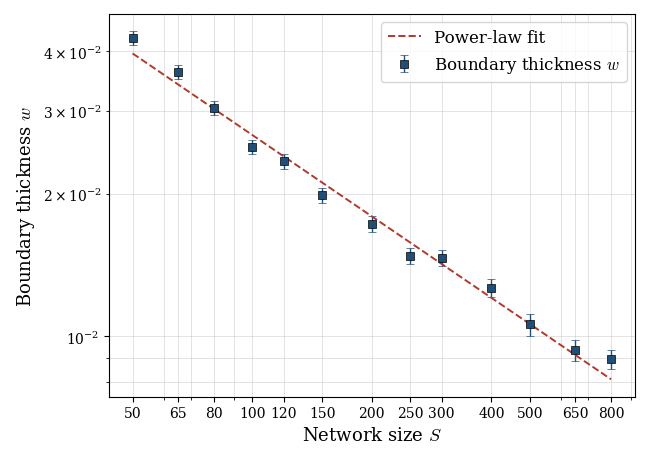}
        \caption{Boundary width vs.\ $S$ (divergence transition).}
        \label{fig:scaling_div}
    \end{subfigure}

    \vspace{0.3cm}

    \begin{subfigure}{0.47\textwidth}
        \centering
        \includegraphics[width=\linewidth]{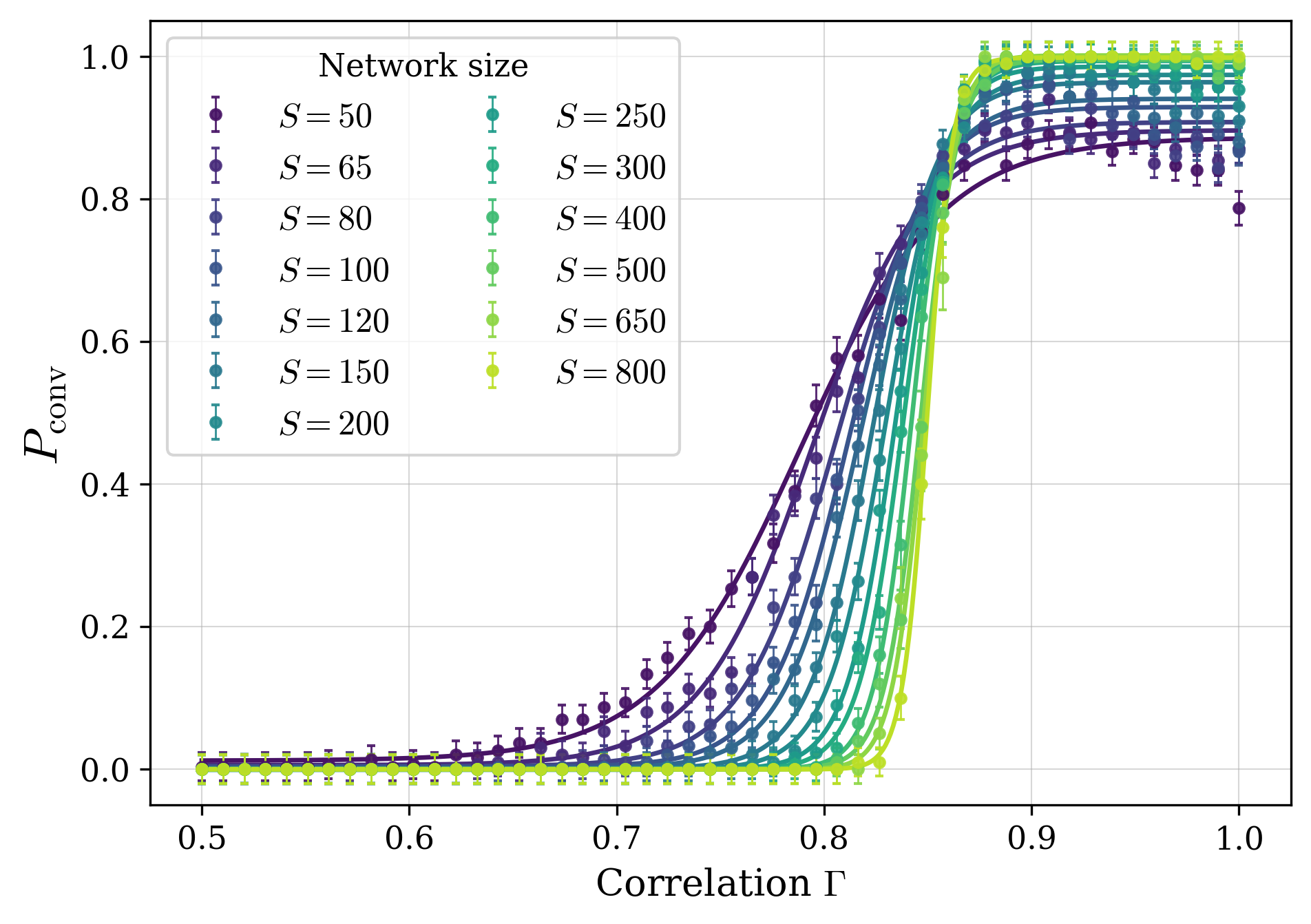}
        \caption{Probability of convergence vs.\ $\Gamma$.}
        \label{fig:prob_conv}
    \end{subfigure}
    \hfill
    \begin{subfigure}{0.47\textwidth}
        \centering
        \includegraphics[width=\linewidth]{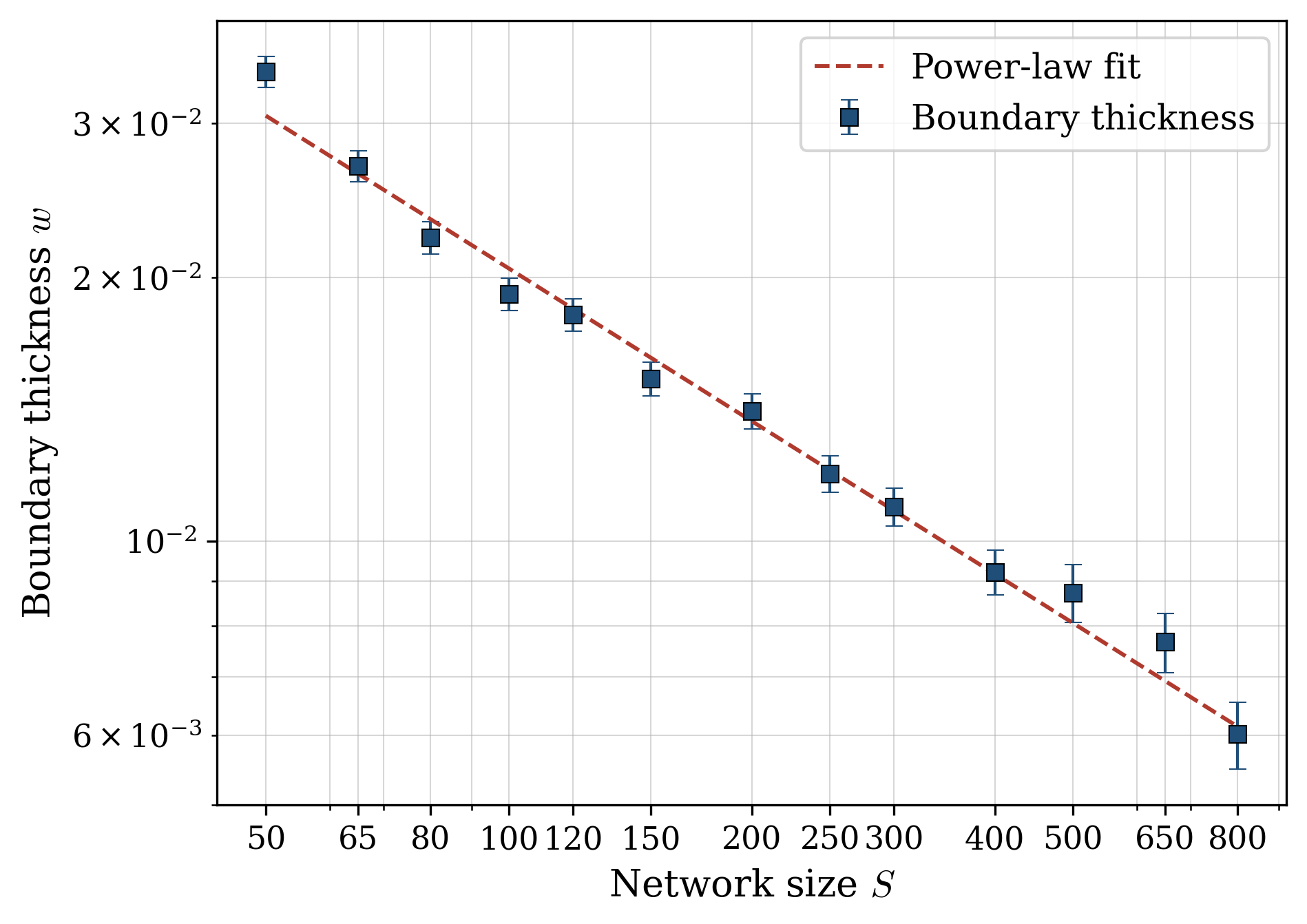}
        \caption{Boundary width vs.\ $S$ (convergence transition).}
        \label{fig:scaling_conv}
    \end{subfigure}

    \caption{Finite-size analysis of the phase boundaries.
    Top row: chaos-to-divergence transition.
    Bottom row: convergence-to-chaos transition.
    Left panels: transition probability fitted by a sigmoid.
    Right panels: boundary width from the sigmoid fit as a
    function of system size, with a power-law fit.
    Parameters: $\mu=1$, $K=1$, $\sigma_K=0.2$, $m=0.5$,
    $\sigma_m=0.2$, $\sigma=1.5$.}
    \label{fig:finite_size}
\end{figure}

The numerical simulations are performed with finite populations of 
consumers and resources ($S=800$ in Fig.~\ref{fig:phase_diag}). 
As a consequence, the sharp phase transitions predicted by DMFT 
in the thermodynamic limit are rounded over a finite region of 
parameter space. To quantify these finite-size effects, we measure 
the probabilities of convergence to a fixed point and of unbounded 
growth as functions of $\Gamma$ for different system sizes $S$ 
(Figs.~\ref{fig:prob_div}--\ref{fig:prob_conv}).
Each curve is fitted to a sigmoidal function of the form:
\begin{equation}
    P(\Gamma) = P_{\min} +
    \frac{P_{\max} - P_{\min}}
    {1 + \exp\!\left(\pm\dfrac{\Gamma - \Gamma_c}{w}\right)},
\end{equation}
where $\Gamma_c$ denotes the midpoint of the transition and $w$ 
characterizes its width. Alternative fitting functions, including 
the hyperbolic tangent, arctangent, and error function, yield 
comparable estimates of the scaling exponents.
A finite-size scaling analysis of $w$ as a function of $S$
(Figs.~\ref{fig:prob_div}--\ref{fig:scaling_conv})
reveals a power-law decay for both phase boundaries:
\begin{equation}
    w_{\mathrm{div/chaos}} \propto S^{-0.57\pm0.01},
    \qquad
    w_{\mathrm{chaos/conv}} \propto S^{-0.58\pm0.02}.
\end{equation}
The two scaling exponents are remarkably close, suggesting a 
similar finite-size rounding of the two transitions. In both cases, 
the transition width vanishes in the thermodynamic limit, consistently 
with the sharp phase boundaries predicted by DMFT.

\section{Conclusions and perspectives}
\label{sec:conclusions}

We have developed a dynamical mean-field theory for large, non-reciprocal MacArthur consumer--resource communities, in which consumption and growth coefficients are drawn from a joint Gaussian distribution parametrised by their correlation $\Gamma$. Within the generating functional formalism, we have derived effective single-component stochastic processes that become exact in the thermodynamic limit, retaining both the retarded feedback between consumers and resources and the temporal fluctuations generated by heterogeneous interactions. A central feature of our approach is that ecological selection and dynamical stability are addressed within a unified theoretical framework, without prescribing the composition of the surviving community \emph{a priori}.

For logistic resource growth, the analysis of the response to weak perturbations recovers the instability threshold previously derived within the cavity formalism~\cite{blumenthal2024phase, rowland2025resource}. The onset of the zero-frequency instability is governed by the interplay between interaction reciprocity and the ratio of surviving consumers to non-depleted resources, with the corresponding boundary given by $S_a/M_a=\Gamma^2$. 

For more general resource supply mechanisms, we have derived a generalised criterion, $S_a/M_a<\Gamma^2\mathcal{A}$, where $\mathcal{A}$ quantifies the relative heterogeneity of local resource susceptibilities. While logistic growth with a uniform growth coefficient yields homogeneous resource responses, alternative supply mechanisms — including chemostat, constant, and sublinear supply — generally lead to $\mathcal{A}<1$, thereby restricting the stability domain at fixed reciprocity and niche packing. This result extends the conventional niche-packing paradigm by establishing that community stability depends not only on the number of available ecological degrees of freedom but also on their heterogeneous response to perturbations.

Our numerical investigations reveal a rich dynamical organisation encompassing stable coexistence, chaotic dynamics, and unbounded population growth. The relative dimensionality of the consumer and resource pools, together with the mean interaction strength, plays a crucial role in shaping the extent of the chaotic regime and the topology of the phase diagram. Furthermore, our finite-size scaling analysis reveals remarkably similar exponents for the rounding of the transitions separating chaos from stable coexistence and unbounded growth, suggesting a possible common mechanism underlying their finite-size behaviour.

Several open questions naturally emerge from our findings. A first challenge is to develop a fully analytical char-
acterisation of the chaotic phase, whose statistical properties have so far been explored through direct numerical
simulations. The dynamical mean-field framework developed here provides a natural starting point. A comple-
mentary direction would consist in computing the complexity of the non-reciprocal MacArthur model through the
Kac–Rice formalism, thereby quantifying the proliferation of unstable fixed points in the thermodynamic limit. The
combination of the two approaches will be the subject of a forthcoming contribution.
Another intriguing question concerns the nature of the point at which the stability and existence boundaries merge,
and whether the associated change in the topology of the phase diagram is accompanied by a true tricritical point.

Further extensions include the introduction of finite immigration, which removes the sharp distinction between surviving and extinct populations and naturally connects our framework to metacommunity models. Finally, relaxing the assumptions of Gaussian statistics and fully connected interaction networks, by considering sparse or heavy-tailed interaction matrices, could reveal novel collective regimes and provide insight into the robustness and possible universality of the phase transitions identified here.

\section{Acknowledgements}
We would like to thank Akshit Goyal and Matteo Sireci for insightful 
discussions. This work was initially supported by the French National 
Research Agency (ANR) through the JCJC project SIDECAR 
(Grant No. ANR-23-CE30-0012-01) and subsequently by the European 
Research Council (ERC) through the Starting Grant SAPHYR 
(Grant No. 101220729).

\bibliography{refs}

\vspace{1.5cm}

\appendix

\section{Average over the disorder}
\label{app:disorder}

To compute the complete generating functional $\overline{Z(\underline{\Psi},\underline{\Phi})}$ we need to average the generating functional at fixed disorder $Z(\underline{\Psi},\underline{\Phi})$, over the disorder. Explicitly, this can be written:

\begin{equation} \begin{split} \overline{Z(\underline{\Psi},\underline{\Phi})} &= \int D \underline{R} \, D \underline{\hat{R}} \, D \underline{S} \, D \underline{\hat{S}} \, P_0(R(0)) \, P_0(S(0)) \\ &\quad \times \exp \left(i(\underline{\Psi} \, \underline{S} + \underline{\Phi} \, \underline{R} ) \right) \\ &\quad \times \exp \left( i\int dt \sum_{\alpha} \hat{R}_{\alpha} \, \left( \frac{\dot{R_{\alpha}}}{R_{\alpha}}-\left( -R_{\alpha}  + h_{R\alpha} \right) \right) \right) \\ &\quad \times \exp \left( i\int dt \sum_{i} \hat{S}_{i} \, \left( \frac{\dot{S_i}}{S_i} - \left( + h_{Si} \right) \right) \right) \\ &\quad \times \overline{A} \times \overline{B} \times \overline{D} \end{split} \end{equation}

with $\overline{A} = \prod_{\alpha} \overline{A_{\alpha}} \,,\quad
    \overline{B} = \prod_i \overline{B_i} \, , \quad \overline{D} = \prod_{i\alpha} \overline{D_{i\alpha}}$.
Let us consider first $A$ and $B$:

\begin{equation} A_{\alpha} = e^{ia_{\alpha}K_{\alpha}} \text{ , } a_{\alpha} = -\int dt \hat{R_{\alpha}}(t) \end{equation}

\begin{equation} B_i = e^{ib_im_i} \text{ , } b_i = \int dt \hat{S_i}(t) \end{equation}

We calculate the averages by assuming a Gaussian measure:
\begin{equation} \overline{A}_{\alpha} = \frac{1}{\sqrt{2\pi \sigma_K^2}} \int dz e^{-\frac{1}{2\sigma_K^2}} e^{ia_{\alpha}z} = e^{-\frac{1}{2} \sigma_K^2 a_{\alpha}^2} \end{equation}

We add the mean value and proceed in the same way for $B_i$, and ultimately we obtain:

\begin{equation} \overline{A} = \exp \left( -iK \sum_{\alpha} \int dt \hat{R_{\alpha}}(t) \right) \exp \left( -\frac{1}{2} \sigma_K^2 \sum_{\alpha} \int dt dt' \hat{R_{\alpha}}(t) \hat{R_{\alpha}}(t') \right) \end{equation}

\begin{equation} \overline{B} = \exp \left( im \sum_{i} \int dt \hat{S_i}(t) \right) \exp \left( -\frac{1}{2} \sigma_m^2 \sum_i \int dt dt' \hat{S_i}(t) \hat{S_i}(t') \right) \end{equation}

Regarding $D$:

\begin{equation} \overline{D_{i\alpha}} = \exp \left( i\frac{\mu}{M} \int dt \left( \hat{R_{\alpha}} S_i - \hat{S_i} R_{\alpha} \right) \right) \overline{ \exp \left( a_{i\alpha} z_1 + b_{i\alpha} z_2 \right)} \end{equation}

with 

\begin{equation} a_{i\alpha} = i\frac{\sigma_c}{\sqrt{M}} \int dt \hat{R_{\alpha}}S_i \ , \hspace{2cm} 
b_{i\alpha} = -i \frac{\sigma_g}{\sqrt{M}} \int dt \hat{S_i} R_{\alpha} \end{equation}

The variables $(z_1 \, z_2)$ are Gaussian with correlation matrix $\Sigma = \begin{pmatrix} 1 & \Gamma \\ \Gamma & 1 \end{pmatrix} $

The integration yields:

\begin{equation} \overline{D_{i\alpha}} = \exp \left( i\frac{\mu}{M} \int dt \left( \hat{R_{\alpha}}S_i - \hat{S_i}R_{\alpha} \right) \right) \exp \left( \frac{1}{2} \left( a_{i\alpha}^2 + 2 \Gamma a_{i\alpha} b_{i\alpha} + b_{i\alpha}^2 \right) \right) \end{equation}

We thus have:

\begin{equation} \begin{split} \overline{D} &= \exp \left( i\mu S \int dt  \left( \frac{1}{M}\sum_{\alpha}\hat{R_{\alpha}} \frac{1}{S}\sum_i S_i - \frac{1}{M}\sum_{\alpha}R_{\alpha} \frac{1}{S}\sum_i \hat{S_i} \right) \right) \\ &\quad \times \exp \left( -\frac{1}{2}\sigma_c^2 S \int dtdt' \frac{1}{M}\sum_{\alpha}\hat{R_{\alpha}}(t)\hat{R_{\alpha}}(t') \frac{1}{S}\sum_iS_i(t)S_i(t') \right) \\ &\quad \times \exp \left( -\frac{1}{2}\sigma_g^2 S \int dtdt' \frac{1}{M}\sum_{\alpha}R_{\alpha}(t)R_{\alpha}(t')\frac{1}{S}\sum_i\hat{S_i}(t)\hat{S_i}(t') \right) \\ &\quad \times \exp \left( \Gamma \sigma_c \sigma_g S \int dtdt' \frac{1}{M}\sum_{\alpha}\hat{R_{\alpha}}(t)R_{\alpha}(t') \frac{1}{S}\sum_i S_i(t) \hat{S_i}(t') \right) \end{split} \end{equation}

Finally, using the definition of the order parameters, we obtain:

\begin{equation}
    \overline{A} = \exp \left( -\frac{1}{2}\sigma_K^2 M \underline{\underline{L_R}} \, \underline{\underline{1}} \right) \exp \left( -iKM \underline{\lambda_R} \, \underline{1} \right)
\end{equation}

\begin{equation}
    \overline{B} = \exp \left( -\frac{1}{2}\sigma_m^2 S \underline{\underline{L_S}} \, \underline{\underline{1}} \right) \exp \left( imS \underline{\lambda_S} \underline{1} \right)
\end{equation}

\begin{equation}
    \underline{\underline{D}} = \exp \left( i\mu S \left( \underline{\lambda_R} \, \underline{M_S} - \underline{\lambda_S} \, \underline{M_R} \right) \right) \exp \left( -\frac{1}{2}\sigma_c^2 S \underline{\underline{L_R}} \, \underline{\underline{Q_S}} \right) \exp \left( -\frac{1}{2}\sigma_g^2 S \underline{\underline{L_S}} \, \underline{\underline{Q_R}} \right) \exp \left( \Gamma \sigma_c \sigma_g S \underline{\underline{K_S}} \, \underline{\underline{K_R}}^t \right)
\end{equation}

\vspace{0.5cm}

\section{Expectation value of a conjugate field}
\label{app:conjugate}

The expectation value $\langle\cdots\rangle_\Omega$, when applied to
conjugate variables alone, vanishes for $\underline{\Psi}=0$ and
$\underline{\Phi}=0$. Taking $\underline{\hat{R}}$ as an example, we
note that

\begin{equation}
    \left\langle \underline{\hat{R}} \right\rangle_{\Omega} =
    \frac{1}{-i Z_{\Omega}}\,\frac{\partial Z_{\Omega}}{\partial \underline{h_R}}
    \,.
\end{equation}

We also note that

\begin{equation}
    Z_{\Omega}(\underline{\Psi},\underline{\Phi},\underline{h_S},
    \underline{h_R}) \propto
    \overline{Z(\underline{\Psi},\underline{\Phi},\underline{h_S},
    \underline{h_R})} \,.
\end{equation}

Provided the normalisation condition $
Z(\underline{\Psi}=0,\underline{\Phi}=0,\underline{h_S},
    \underline{h_R}) = 1 $, we deduce that

\begin{equation}
    \left\langle \underline{\hat{R}} \right\rangle_{\Omega,\,
    \underline{\Psi}=0,\,\underline{\Phi}=0} =
    \frac{1}{-i Z_{\Omega}}\,
    \frac{\partial Z_{\Omega}(\underline{\Psi}=0,\underline{\Phi}=0)}
    {\partial \underline{h_R}} \propto
    \frac{\partial\,
    \overline{Z(\underline{\Psi}=0,\underline{\Phi}=0)}}
    {\partial \underline{h_R}} = 0 \,.
\end{equation}

This implies $
    \underline{\lambda_R} =
    \left\langle \underline{\hat{R}} \right\rangle_{\Omega} = 0$.
By the same argument applied to the species field,
\begin{equation}
    \underline{\lambda_S} = 0\,,\quad
    \underline{\underline{L_R}} = 0\,,\quad
    \underline{\underline{L_S}} = 0 \,.
\end{equation}

Substituting these results into the saddle-point equations gives

\begin{equation}
    \underline{\hat{M}_S}=0\,,\quad
    \underline{\hat{M}_R}=0\,,\quad
    \underline{\underline{\hat{Q}_S}}=0\,,\quad
    \underline{\underline{\hat{Q}_R}}=0 \,.
\end{equation}

\vspace{0.5cm}

\section{Effective process}
\label{app:typical}

We show that the effective stochastic process corresponds exactly to the
typical process of a randomly chosen component (a species or a resource).
More precisely, for any function $f$,

\begin{equation}
    \frac{1}{M} \sum_{\alpha} f(\underline{R}_{\alpha}) =
    \left\langle f(\underline{R}) \right\rangle_{\mathrm{eff}}
    \quad \text{with probability 1 as } M \to \infty \,,
\end{equation}

where

\begin{equation}
    f(\underline{R}) = \left\{ f(R(t))\right\}_t \,.
\end{equation}

This means that drawing the disorder once and simulating the trajectories
of the $M$ components yields the same distribution of trajectories as
running $M$ independent realisations of the effective single-component
process. We now prove this statement.

Let

\begin{equation}
    \underline{F} = \frac{1}{M} \sum_{\alpha} f(\underline{R}_\alpha)
    \,.
\end{equation}

Introducing $\underline{F}$ as an additional order parameter, the
generating functional can be rewritten as

\begin{equation}
    \overline{Z(\underline{\Psi},\underline{\Phi})} =
    \int D\theta\,D\hat{\theta}\,D\underline{F}\,D\underline{\hat{F}}\,
    \exp\!\left( S(\psi_F + \phi + \Omega_F) \right) \,,
\end{equation}

where

\begin{equation}
    \psi_F = \psi + i \gamma \,\underline{\hat{F}}\,\underline{F}
\end{equation}

and

\begin{equation}
\begin{split}
    \Omega_F &= \frac{1}{S}\log\int D\underline{R}\,D\underline{\hat{R}}\,
    D\underline{S}\,D\underline{\hat{S}}\,P_0\,
    e^{i(\underline{\Psi}\,\underline{S}+\underline{\Phi}\,\underline{R})}
    e^{i\underline{\hat{R}}\!\left(\frac{\underline{\dot{R}}}{\underline{R}}
    -(\underline{h_R}-\underline{R})\right)}
    e^{i\underline{\hat{S}}\!\left(\frac{\underline{\dot{S}}}{\underline{S}}
    -\underline{h_S}\right)} \\
    &\quad\times\exp\!\left(-i\underline{\underline{\hat{Q}_R}}
    \,\underline{R}\cdot\underline{R}
    -i\underline{\underline{\hat{K}_R}}
    \,\underline{R}\cdot\underline{\hat{R}}
    -i\underline{\underline{\hat{L}_R}}
    \,\underline{\hat{R}}\cdot\underline{\hat{R}}
    -i\underline{\hat{M_R}}\,\underline{R}\cdot 1
    -i\underline{\hat{\lambda}_R}\,\underline{\hat{R}}\cdot 1\right) \\
    &\quad\times\exp\!\left(-i\underline{\underline{\hat{Q}_S}}
    \,\underline{S}\cdot\underline{S}
    -i\underline{\underline{\hat{K}_S}}
    \,\underline{S}\cdot\underline{\hat{S}}
    -i\underline{\underline{\hat{L}_S}}
    \,\underline{\hat{S}}\cdot\underline{\hat{S}}
    -i\underline{\hat{M_S}}\,\underline{S}\cdot 1
    -i\underline{\hat{\lambda}_S}\,\underline{\hat{S}}\cdot 1\right) \\
    &\quad\times\exp\!\left(-i\underline{\hat{F}}\,
    f(\underline{R})\cdot 1\right).
\end{split}
\end{equation}

From this we identify the probability distribution of $\underline{F}$:

\begin{equation}
    P(\underline{F}) = \int D\theta\,D\hat{\theta}\,D\underline{\hat{F}}\,
    \exp\!\left(S\bigl(\psi_F + \phi +
    \Omega_F(\underline{\Psi}=0,\underline{\Phi}=0)\bigr)\right).
\end{equation}

In the thermodynamic limit, the probability measure for $\underline{F}$
concentrates at the saddle point, so $\underline{F}$ takes a definite
value with probability~1, determined by

\begin{equation}
    \frac{\partial}{\partial\theta}(\text{action}) = 0\,,\quad
    \frac{\partial}{\partial\hat{\theta}}(\text{action}) = 0
\end{equation}
along with
\begin{equation}
    \frac{\partial}{\partial\underline{F}}(\text{action}) = 0\,,\quad
    \frac{\partial}{\partial\underline{\hat{F}}}(\text{action}) = 0 \,.
\end{equation}

These conditions lead to $
    \underline{F} = \left\langle f(\underline{R})\right\rangle_{\mathrm{eff}}$. A similar argument can be used for determining the effective process for the species.

\vspace{0.5cm}

\section{Connection with the cavity approach}
\label{app:cavity}

We present the cavity method as an alternative derivation of the DMFT
equations, carried out for concreteness with logistic resource supply. The basic idea of the cavity method consists in adding a single species/resource to a bath made of a lot of species/resources whose statistical properties are identical to that single species/resource. We add a resource $\alpha=0$ and a species $i=0$ to the system, so that
the original components now evolve as

\begin{equation}
    \dot{\widetilde{R}}_{\alpha} = \widetilde{R}_{\alpha}\!\left(
    K_{\alpha} - \widetilde{R}_{\alpha} - \sum_i C_{i\alpha} \widetilde{S}_i
    - C_{0\alpha}S_0 + h_{\widetilde{R}_\alpha}\right)
\end{equation}

\begin{equation}
    \dot{\widetilde{S}}_i = \widetilde{S}_i\!\left(
    \sum_{\alpha} G_{i\alpha} \widetilde{R}_{\alpha} + G_{i0}R_0 - m_i + h_{\widetilde{S}_i}\right)
\end{equation}

while the added components satisfy

\begin{equation}
    \dot{R}_{0} = R_{0}\!\left( K_{0} - R_{0}
    - \sum_i C_{i0}\widetilde{S}_i - C_{00}S_0 + h_{R_0}\right)
\end{equation}

\begin{equation}
    \dot{S}_0 = S_0\!\left( \sum_{\alpha} G_{0\alpha}\widetilde{R}_{\alpha}
    + G_{00}R_0 - m_0 + h_{S_0}\right).
\end{equation}

Here $\widetilde{R}_{\alpha}$ and $\widetilde{S}_i$ denote the original
components as solutions of the system in the presence of the added species
and resource. To first order in the perturbation introduced by the new
components,

\begin{equation}
    \widetilde{R}_{\alpha}(t) = R_{\alpha}(t)
    - \sum_{\beta}\!\int_0^t\! dt'\,
    \frac{\partial R_{\alpha}(t)}{\partial h_{R_\beta}(t')}\,
    d_{0\beta}\,S_0(t')
    + \sum_j\!\int_0^t\! dt'\,
    \frac{\partial R_{\alpha}(t)}{\partial h_{Sj}(t')}\,g_{j0}\,R_0(t')
\end{equation}

\begin{equation}
    \widetilde{S}_{i}(t) = S_{i}(t)
    - \sum_{\beta}\!\int_0^t\! dt'\,
    \frac{\partial S_{i}(t)}{\partial h_{R_\beta}(t')}\,
    d_{0\beta}\,S_0(t')
    + \sum_j\!\int_0^t\! dt'\,
    \frac{\partial S_{i}(t)}{\partial h_{Sj}(t')}\,g_{j0}\,R_0(t').
\end{equation}

The mean-field contribution from $\mu/M \sim 1/M$ is subleading compared
with the fluctuating term $\sigma_c d_{0\beta} \sim 1/\sqrt{M}$, which
dominates the perturbation of $h_{R\beta}$; we proceed analogously for
$G$. We introduce the compact notation

\begin{align}
    \underline{\underline{\chi_{\alpha\beta}^R}} &=
    \frac{\partial\underline{R_{\alpha}}}{\partial\underline{h_{R_\beta}}}
    \qquad &
    \underline{\underline{\chi_{i\alpha}^S}} &=
    \frac{\partial\underline{S_{i}}}{\partial\underline{h_{R_\alpha}}} \\
    \underline{\underline{\nu_{\alpha i}^R}} &=
    \frac{\partial\underline{R_{\alpha}}}{\partial\underline{h_{S_i}}}
    \qquad &
    \underline{\underline{\nu_{ij}^S}} &=
    \frac{\partial\underline{S_{i}}}{\partial\underline{h_{S_j}}} \,.
\end{align}

Substituting $\widetilde{R}$ and $\widetilde{S}$ into the equations of
motion for $R_0$ and $S_0$ gives

\begin{equation}
    \underline{\!\left(\frac{\dot{R}_0}{R_0}\right)} =
    K_{0} - \underline{R_{0}}
    - \sum_i C_{i0}\!\left(\underline{S_{i}}
    - \sum_{\beta}d_{0\beta}\underline{\underline{\chi_{i\beta}^S}}
    \,\underline{S_0}
    + \sum_j g_{j0}\underline{\underline{\nu_{ij}^S}}\underline{R_0}
    \right)
    - C_{00}\underline{S_0} + \underline{h_{R_0}}
\end{equation}

\begin{equation}
    \underline{\!\left(\frac{\dot{S}_0}{S_0}\right)} =
    \sum_{\alpha}G_{0\alpha}\!\left(\underline{R_{\alpha}}
    - \sum_{\beta}d_{0\beta}
    \underline{\underline{\chi_{\alpha\beta}^R}}\,\underline{S_0}
    + \sum_j g_{j0}\underline{\underline{\nu_{\alpha j}^R}}\,\underline{R_0}
    \right)
    + G_{00}\underline{R_0} - m_0 + \underline{h_{S_0}} \,.
\end{equation}

Neglecting terms of order $1/\sqrt{S}$ then gives

\begin{equation}
    \underline{\!\left(\frac{\dot{R}_0}{R_0}\right)} =
    K_{0} - \underline{R_{0}} - \sum_i C_{i0}\,\underline{S_{i}}
    + \sum_{i,\beta}C_{i0}d_{0\beta}
    \underline{\underline{\chi_{i\beta}^S}}\,\underline{S_0}
    - \sum_{i,j}C_{i0}g_{j0}
    \underline{\underline{\nu_{ij}^S}}\underline{R_0}
    + \underline{h_{R_0}}
\end{equation}

\begin{equation}
    \underline{\!\left(\frac{\dot{S}_0}{S_0}\right)} =
    \sum_{\alpha}G_{0\alpha}\,\underline{R_{\alpha}}
    - \sum_{\alpha,\beta}G_{0\alpha}d_{0\beta}
    \underline{\underline{\chi_{\alpha\beta}^R}}\,\underline{S_0}
    + \sum_{\alpha,j}G_{0\alpha}g_{j0}
    \underline{\underline{\nu_{\alpha j}^R}}\,\underline{R_0}
    - m_0 + \underline{h_{S_0}} \,.
\end{equation}

We now examine each term in turn. The term $-\sum_i C_{i0}\underline{S_i}$
is a weighted sum of the Gaussian random variables $C_{i0}$, hence
itself Gaussian. Its first and second moments are

\begin{equation}
    \left\langle -\sum_i C_{i0}\,\underline{S_i}\right\rangle =
    -\sum_i\langle C_{i0}\rangle\,\underline{S_i} =
    -\frac{\mu}{M}\sum_i\underline{S_i}
\end{equation}

\begin{equation}
    \left\langle\!\left(-\sum_i C_{i0}\,\underline{S_i}\right)
    \!\left(-\sum_j C_{j0}\,\underline{S_j}\right)\!\right\rangle =
    \sum_{i,j}\langle C_{i0}C_{j0}\rangle\,\underline{S_i}\,\underline{S_j}
    = \sum_{i,j}\!\left\langle\!\left(\frac{\mu}{M}+\frac{\sigma_c}{\sqrt{M}} d_{i0}\right)
    \!\left(\frac{\mu}{M}+\frac{\sigma_c}{\sqrt{M}} d_{j0}\right)\!\right\rangle
    \underline{S_i}\,\underline{S_j}
\end{equation}

\begin{equation}
    = \frac{\mu^2}{M^2}\sum_{i,j}\underline{S_i}\,\underline{S_j}
    + \frac{\sigma_c^2}{M}\sum_i\underline{S_i}\,\underline{S_i} \,.
\end{equation}

The first term is of order unity in the thermodynamic limit 
and corresponds exactly to the squared mean of the effective 
field, as given by Eq.~(106). It therefore cancels when 
computing the variance. 
Indeed, by considering $\underline{\underline{Q_S}} = \frac{1}{S}\underline{S}
\cdot\underline{S}$, the variance reduces to

\begin{equation}
    \left\langle\!\left(-\sum_i C_{i0}\,\underline{S_i}\right)
    \!\left(-\sum_j C_{j0}\,\underline{S_j}\right)\!\right\rangle_c =
    \frac{\sigma_c^2}{M}\sum_i\underline{S_i}\,\underline{S_i} = \frac{\sigma_c^2}{\gamma} \underline{\underline{Q_S}} \,.
\end{equation}

The term $\sum_{i,\beta}C_{i0}d_{0\beta}
\underline{\underline{\chi_{i\beta}^S}}\,\underline{S_0}$ has variance
of order $1/S$, so it becomes deterministic and equal to its mean in the
thermodynamic limit:

\begin{equation}
    \left\langle\sum_{i,\beta}C_{i0}d_{0\beta}
    \underline{\underline{\chi_{i\beta}^S}}\,\underline{S_0}\right\rangle
    = \sum_{i,\beta}\langle C_{i0}\rangle\langle d_{0\beta}\rangle
    \underline{\underline{\chi_{i\beta}^S}}\,\underline{S_0} = 0 \,.
\end{equation}

Similarly, the term $-\sum_{i,j}C_{i0}g_{j0}
\underline{\underline{\nu_{ij}^S}}\underline{R_0}$ concentrates at its
mean:

\begin{equation}
    \left\langle -\sum_{i,j}C_{i0}g_{j0}
    \underline{\underline{\nu_{ij}^S}}\underline{R_0}\right\rangle =
    -\sum_{i,j}\langle C_{i0}g_{j0}\rangle
    \underline{\underline{\nu_{ij}^S}}\underline{R_0}
    = -\sum_i\langle d_{i0}g_{i0}\rangle
    \underline{\underline{\nu_{ii}^S}}\underline{R_0}
    = -\frac{\Gamma\sigma_c\sigma_g}{M}
    \sum_i\underline{\underline{\nu_{ii}^S}}\underline{R_0} \,.
\end{equation}

We define the mean response function of the species

\begin{equation}
    \underline{\underline{G_S}} =
    \frac{1}{S}\sum_i\underline{\underline{\nu_{ii}^S}} \,.
\end{equation}

Collecting all terms, the effective equation for resource $R_0$ is

\begin{equation}
    \dot{R}_0(t) = R_0(t)\!\left( K - R_0(t)
    - \frac{\mu}{\gamma}M_S(t)
    - \frac{\Gamma}{\gamma}\sigma_c\sigma_g\!
    \int_0^t\! dt'\,G_S(t,t')R_0(t')
    + h_{R_0}(t) + \eta_R(t) \right)
\end{equation}

with

\begin{align}
    \underline{M_S} &= \frac{1}{S}\sum_i\underline{S_i} \qquad &
    \underline{\underline{G_S}} &=
    \frac{1}{S}\sum_i\underline{\underline{\nu_{ii}^S}}
\end{align}

\begin{equation}
    \langle\eta_R(t)\rangle = 0\,,\quad
    \langle\eta_R(t)\,\eta_R(t')\rangle =
    \sigma_K^2 + \frac{\sigma_c^2}{\gamma}\,Q_S(t,t')
\end{equation}

\begin{equation}
    \underline{\underline{Q_S}} =
    \frac{1}{S}\sum_i\underline{S_i}\,\underline{S_i} \,.
\end{equation}

Proceeding identically for the species, one obtains

\begin{equation}
    \dot{S}_0(t) = S_0(t)\!\left(\mu M_R(t)
    - \Gamma\sigma_c\sigma_g\!
    \int_0^t\! dt'\,G_R(t,t')S_0(t') - m + h_{S_0}(t) + \eta_S(t)\right)
\end{equation}

\begin{align}
    \underline{M_R} &= \frac{1}{M}\sum_{\alpha}\underline{R_{\alpha}}
    \qquad &
    \underline{\underline{G_R}} &=
    \frac{1}{M}\sum_{\alpha}\underline{\underline{\chi_{\alpha\alpha}^R}}
\end{align}

\begin{equation}
    \langle\eta_S(t)\rangle = 0\,,\quad
    \langle\eta_S(t)\,\eta_S(t')\rangle =
    \sigma_m^2 + \sigma_g^2\,Q_R(t,t')
\end{equation}

\begin{equation}
    \underline{\underline{Q_R}} =
    \frac{1}{M}\sum_{\alpha}\underline{R_{\alpha}}\,\underline{R_{\alpha}}
    \,.
\end{equation}

The final step of the cavity method is to close the loop by asserting
that the order parameters, defined as arithmetic averages over the
components of the original system (without species and resource 0),
are equal to the averages over the effective process for the added
component~0:

\begin{align}
    \underline{M_R} &= \left\langle\underline{R_0}\right\rangle \qquad &
    \underline{M_S} &= \left\langle\underline{S_0}\right\rangle \\
    \underline{\underline{G_R}} &=
    \left\langle\underline{\underline{\chi_{00}^R}}\right\rangle \qquad &
    \underline{\underline{G_S}} &=
    \left\langle\underline{\underline{\nu_{00}^S}}\right\rangle \\
    \underline{\underline{Q_R}} &=
    \left\langle\underline{R_0}\,\underline{R_0}\right\rangle \qquad &
    \underline{\underline{Q_S}} &=
    \left\langle\underline{S_0}\,\underline{S_0}\right\rangle \,.
\end{align}

\vspace{0.5cm}

\section{Fixed-point analysis for logistic resource supply}
\label{app:fixedpoint}

Here we develop in detail the fixed point analysis, starting from the stochastic effective equations. It gives us self-consistent equations for the order parameters and the distributions of the abundances for consumers and resources.

Suppose the dynamical system possesses a fixed point. If the dynamics are started at this fixed point, the first and second moments are
time-independent:

\begin{align}
    M_R(t) &= \langle R(t)\rangle = M_R \qquad &
    M_S(t) &= \langle S(t)\rangle = M_S \\
    Q_R(t,t') &= \langle R(t)R(t')\rangle = q_R \qquad &
    Q_S(t,t') &= \langle S(t)S(t')\rangle = q_S \,.
\end{align}

The response functions are stationary: $G(t,t') = G(|t-t'|) = G(\tau)$.
We introduce the integrated responses

\begin{align}
    \chi_R &= \int_0^{\infty}d\tau\,G_R(\tau) \qquad &
    \chi_S &= \int_0^{\infty}d\tau\,G_S(\tau) \,.
\end{align}

At the fixed point the noise becomes a static random variable
$\eta(t) = \eta^*$:

\begin{equation}
    \eta_R^* = \sqrt{\sigma_K^2+\frac{\sigma_c^2}{\gamma}\,q_S}\;z_R
    \,,\qquad
    \eta_S^* = \sqrt{\sigma_m^2+\sigma_g^2\,q_R}\;z_S \,,
\end{equation}

where $z_R$ and $z_S$ are independent standard Gaussian variables. The
fixed-point equations for the abundances are

\begin{equation}
    R^*\!\left(K - R^* - \frac{\mu}{\gamma}M_S^*
    - \frac{\Gamma}{\gamma}\sigma_c\sigma_g\chi_S R^*
    + \eta_R^* + h_R\right) = 0
\end{equation}

\begin{equation}
    S^*\!\left(\mu M_R^* - \Gamma\sigma_c\sigma_g\chi_R S^*
    - m + \eta_S^* + h_S\right) = 0 \,,
\end{equation}

which admit the solutions

\begin{equation}
    R^* = \frac{K-\frac{\mu}{\gamma}M_S^* + h_R
    + \sqrt{\sigma_K^2+\frac{\sigma_c^2}{\gamma}\,q_S}\;z_R}
    {1+\frac{\Gamma}{\gamma}\sigma_c\sigma_g\chi_S}
    \quad\text{or}\quad R^*=0
\end{equation}

\begin{equation}
    S^* = \frac{\mu M_R^* - m + h_S
    + \sqrt{\sigma_m^2+\sigma_g^2\,q_R}\;z_S}
    {\Gamma\sigma_c\sigma_g\chi_R}
    \quad\text{or}\quad S^*=0 \,.
\end{equation}

Imposing positivity, the physical solutions are

\begin{equation}
    R^* = \max\!\left(
    \frac{K-\frac{\mu}{\gamma}M_S^* + h_R
    + \sqrt{\sigma_K^2+\frac{\sigma_c^2}{\gamma}\,q_S}\;z_R}
    {1+\frac{\Gamma}{\gamma}\sigma_c\sigma_g\chi_S}\,,\,0\right)
\end{equation}

\begin{equation}
    S^* = \max\!\left(
    \frac{\mu M_R^* - m + h_S
    + \sqrt{\sigma_m^2+\sigma_g^2\,q_R}\;z_S}
    {\Gamma\sigma_c\sigma_g\chi_R}\,,\,0\right).
\end{equation}

The zero solution is unstable whenever the nonzero solution is positive. As one may observe in Fig. \ref{fig:abundance}, the dynamical mean field prediction for the abundance distribution is very accurate and coincides quite well with histograms directly obtained from numerical simulation of the dynamical system. The histogram is obtained from $400$ realisations of the process with $S=100$ species and $M=60$ resources.

\subsection{Self-consistent equations}

From the stationary abundances, the order parameters satisfy
self-consistent equations. Computing $\chi_R$ explicitly,

\begin{equation}
    \chi_R = \left.\frac{d}{dh_R}\langle R^*\rangle\right|_{h_R=0}
\end{equation}

with

\begin{equation}
    \langle R^*\rangle = \int_{z_{\min}}^{\infty}\!Dz\,
    \frac{K-\frac{\mu}{\gamma}M_S^* + h_R
    + \sqrt{\sigma_K^2+\frac{\sigma_c^2}{\gamma}\,q_S}\;z}
    {1+\frac{\Gamma}{\gamma}\sigma_c\sigma_g\chi_S} \,,
\end{equation}

where $Dz$ denotes the standard Gaussian measure and

\begin{equation}
    z_{\min} = -\frac{K - \frac{\mu}{\gamma}M_S + h_R}
    {\sqrt{\sigma_K^2+\frac{\sigma_c^2}{\gamma}q_S}} \,.
\end{equation}

The other order parameters in this expression are defined as statistical properties of the bath. And the perturbation field $h_R$ is local, only applied on the specific single-component we consider. This means that they do not depend on $h_R$. This is an important technical point in the computation of the derivative over $h_R$. Then we get:

\begin{equation}
    \chi_R = \frac{1}{1+\frac{\Gamma}{\gamma}\sigma_c\sigma_g\chi_S}
    \int_{-\Delta_R}^{\infty}\!Dz
\end{equation}

with the cut-off:
\begin{equation}
    \Delta_R = \frac{K-\frac{\mu}{\gamma}M_S}
    {\sqrt{\sigma_K^2+\frac{\sigma_c^2}{\gamma}q_S}} \,.
\end{equation}

Analogously,

\begin{equation}
    \chi_S = \frac{1}{\Gamma\sigma_c\sigma_g\chi_R}
    \int_{-\Delta_S}^{\infty}\!Dz
\end{equation}

with

\begin{equation}
    \Delta_S = \frac{\mu M_R - m}
    {\sqrt{\sigma_m^2+\sigma_g^2 q_R}} \,.
\end{equation}

We introduce the functions to identify higher moments of the Gaussian integrals (with $l=0,1,2$):

\begin{equation}
    w_l(\Delta) = \int_{-\infty}^{\Delta}(\Delta-z)^l\,Dz \,,
\end{equation}
They correspond respectively to

\begin{equation}
    w_0(\Delta) = \frac{1}{2}\!\left(1+\mathrm{erf}\!
    \left(\frac{\Delta}{\sqrt{2}}\right)\right)
\end{equation}

\begin{equation}
    w_1(\Delta) = \frac{1}{2}\!\left(\sqrt{\frac{2}{\pi}}\,
    e^{-\Delta^2/2}
    + \Delta\!\left(1+\mathrm{erf}\!\left(\frac{\Delta}{\sqrt{2}}
    \right)\right)\right)
\end{equation}

\begin{equation}
    w_2(\Delta) = \frac{1}{2}(1+\Delta^2)
    \!\left(1+\mathrm{erf}\!\left(\frac{\Delta}{\sqrt{2}}\right)\right)
    + \frac{\Delta}{\sqrt{2\pi}}\,e^{-\Delta^2/2} \,.
\end{equation}

With this notation, the full set of self-consistent equations reads

\begin{align}
    M_R &= \frac{\sqrt{\sigma_K^2+\frac{\sigma_c^2}{\gamma}q_S}}
    {1+\frac{\Gamma}{\gamma}\sigma_c\sigma_g\chi_S}\,w_1(\Delta_R)
    \qquad &
    M_S &= \frac{\sqrt{\sigma_m^2+\sigma_g^2 q_R}}
    {\Gamma\sigma_c\sigma_g\chi_R}\,w_1(\Delta_S) \\
    q_R &= \frac{\sigma_K^2+\frac{\sigma_c^2}{\gamma}q_S}
    {\left(1+\frac{\Gamma}{\gamma}\sigma_c\sigma_g\chi_S\right)^2}
    \,w_2(\Delta_R)
    \qquad &
    q_S &= \frac{\sigma_m^2+\sigma_g^2 q_R}
    {\left(\Gamma\sigma_c\sigma_g\chi_R\right)^2}\,w_2(\Delta_S) \\
    \chi_R &= \frac{1}{1+\frac{\Gamma}{\gamma}\sigma_c\sigma_g\chi_S}
    \,w_0(\Delta_R)
    \qquad &
    \chi_S &= \frac{1}{\Gamma\sigma_c\sigma_g\chi_R}\,w_0(\Delta_S) \\
    \Delta_S &= \frac{\mu M_R-m}{\sqrt{\sigma_m^2+\sigma_g^2 q_R}}
    \qquad &
    \Delta_R &= \frac{K-\frac{\mu}{\gamma}M_S}
    {\sqrt{\sigma_K^2+\frac{\sigma_c^2}{\gamma}q_S}} \,.
\end{align}

The existence condition for a self-consistent fixed-point solution,
derived from the self-consistency equations for $\chi_R$ and $\chi_S$,
is established in Section~\ref{sec:dmft} and reads $S_a/M_a < 1$.










\vspace{0.5cm}
\section{Stability analysis for logistic resource supply}
\label{app:stability_logistic}

We carry out the linear stability analysis of the fixed point for the
case of logistic resource supply; the generalisation to arbitrary supply
functions is given in ~\ref{app:stability_general}. Rather than
computing the full spectrum of the Jacobian, we exploit the
single-component DMFT equations and apply a fluctuating environmental
perturbation. This ensures stationarity in a statistical sense, allowing
the Wiener--Khinchin theorem to close the equations. The original
microscopic equations with an environmental perturbation of amplitude
$\epsilon$ are

\begin{equation}
    \dot{R}_{\alpha} = R_{\alpha}\!\left(K_{\alpha} - R_{\alpha}
    - \sum_i C_{i\alpha}S_i + \epsilon\,\xi_{R_\alpha}\right)
\end{equation}

\begin{equation}
    \dot{S}_i = S_i\!\left(\sum_{\alpha}G_{i\alpha}R_{\alpha}
    - m_i + \epsilon\,\xi_{Si}\right)
\end{equation}

where $\xi_{R\alpha}$ and $\xi_{Si}$ are independent Gaussian white
noises satisfying

\begin{equation}
    \langle\xi_{R\alpha}(t)\rangle = 0\,,\quad
    \langle\xi_{R\alpha}(t)\,\xi_{R\beta}(t')\rangle =
    \delta_{\alpha\beta}\,\delta(t-t')
\end{equation}

\begin{equation}
    \langle\xi_{Si}(t)\rangle = 0\,,\quad
    \langle\xi_{Si}(t)\,\xi_{Sj}(t')\rangle =
    \delta_{ij}\,\delta(t-t') \,.
\end{equation}

Passing to the DMFT description, the effective stochastic equations are

\begin{equation}
    \dot{R}(t) = R(t)\!\left(K - R(t) - \frac{\mu}{\gamma}M_S(t)
    - \frac{\Gamma}{\gamma}\sigma_c\sigma_g\!
    \int_0^t\! dt'\,G_S(t,t')R(t')
    + \eta_R(t) + \epsilon\,\xi_R(t)\right)
\end{equation}

\begin{equation}
    \dot{S}(t) = S(t)\!\left(\mu M_R(t)
    - \Gamma\sigma_c\sigma_g\!
    \int_0^t\! dt'\,G_R(t,t')S(t')
    - m + \eta_S(t) + \epsilon\,\xi_S(t)\right) \,,
\end{equation}

where

\begin{equation}
    \langle\xi_R(t)\rangle=0\,,\quad
    \langle\xi_R(t)\,\xi_R(t')\rangle=\delta(t-t')
\end{equation}

\begin{equation}
    \langle\xi_S(t)\rangle=0\,,\quad
    \langle\xi_S(t)\,\xi_S(t')\rangle=\delta(t-t') \,.
\end{equation}

We write the first-order perturbations around the fixed point as

\begin{equation}
    R(t) = R^* + \epsilon\,r(t)\,,\qquad S(t) = S^* + \epsilon\,s(t)
\end{equation}

and the corresponding noise perturbations as

\begin{equation}
    \eta_R(t) = \eta_R^* + \epsilon\,\nu_R(t)\,,\qquad
    \eta_S(t) = \eta_S^* + \epsilon\,\nu_S(t) \,.
\end{equation}

Expanding to first order in $\epsilon$,

\begin{equation}
    \dot{r} = R^*\!\left(-r
    - \frac{\Gamma}{\gamma}\sigma_c\sigma_g\!
    \int_0^t\! dt'\,G_S(t,t')r(t')
    + \nu_R(t) + \xi_R(t)\right)
    + r\!\left(K - R^* - \frac{\mu}{\gamma}M_S^*
    - \frac{\Gamma}{\gamma}\sigma_c\sigma_g\chi_S R^* + \eta_R^*\right)
\end{equation}

\begin{equation}
    \dot{s} = S^*\!\left(-\Gamma\sigma_c\sigma_g\!
    \int_0^t\! dt'\,G_R(t,t')s(t') + \nu_S(t) + \xi_S(t)\right)
    + s\!\left(\mu M_R^* - \Gamma\sigma_c\sigma_g\chi_R S^* - m
    + \eta_S^*\right).
\end{equation}

\subsubsection{Extinction}

For $R^*=0$ (the same reasoning applies to $S^*=0$), the perturbation
equation reduces to

\begin{equation}
    \dot{r} = r\!\left(K - R^* - \frac{\mu}{\gamma}M_S^*
    - \frac{\Gamma}{\gamma}\sigma_c\sigma_g\chi_S R^* + \eta_R^*\right).
\end{equation}

If the nonzero solution is negative it is unphysical, so only $R^*=0$
is retained. The quantity in parentheses is then negative, so the zero
solution is stable; the component remains at zero and does not fluctuate
to first order.

\subsubsection{Non-extinction}

For $R^*\neq 0$ and $S^*\neq 0$, the fixed-point condition cancels the
second term in each equation, leaving

\begin{equation}
    \dot{r} = R^*\!\left(-r
    - \frac{\Gamma}{\gamma}\sigma_c\sigma_g\!
    \int_0^t\! dt'\,G_S(t,t')r(t') + \nu_R(t) + \xi_R(t)\right)
\end{equation}

\begin{equation}
    \dot{s} = S^*\!\left(-\Gamma\sigma_c\sigma_g\!
    \int_0^t\! dt'\,G_R(t,t')s(t') + \nu_S(t) + \xi_S(t)\right).
\end{equation}

Taking the temporal Fourier transform (assuming it exists),

\begin{equation}
    i\omega\,\tilde{r}(\omega) = R^*\!\left(-\tilde{r}
    - \frac{\Gamma}{\gamma}\sigma_c\sigma_g\tilde{G}_S\,\tilde{r}
    + \tilde{\nu}_R + \tilde{\xi}_R\right)
\end{equation}

\begin{equation}
    i\omega\,\tilde{s}(\omega) = S^*\!\left(
    -\Gamma\sigma_c\sigma_g\tilde{G}_R\,\tilde{s}
    + \tilde{\nu}_S + \tilde{\xi}_S\right),
\end{equation}

which yield

\begin{equation}
    \tilde{r}(\omega) = \frac{\tilde{\nu}_R(\omega)+\tilde{\xi}_R(\omega)}
    {\dfrac{i\omega}{R^*} + 1
    + \frac{\Gamma}{\gamma}\sigma_c\sigma_g\tilde{G}_S(\omega)}
\end{equation}

\begin{equation}
    \tilde{s}(\omega) = \frac{\tilde{\nu}_S(\omega)+\tilde{\xi}_S(\omega)}
    {\dfrac{i\omega}{S^*} + \Gamma\sigma_c\sigma_g\tilde{G}_R(\omega)} \,.
\end{equation}

We focus on the zero-frequency mode, whose divergence signals instability:

\begin{equation}
    |\tilde{r}(0)|^2 = \left|\frac{\tilde{\nu}_R(0)+\tilde{\xi}_R(0)}
    {1+\frac{\Gamma}{\gamma}\sigma_c\sigma_g\tilde{G}_S(0)}\right|^2
\end{equation}

\begin{equation}
    |\tilde{s}(0)|^2 = \left|\frac{\tilde{\nu}_S(0)+\tilde{\xi}_S(0)}
    {\Gamma\sigma_c\sigma_g\tilde{G}_R(0)}\right|^2 \,.
\end{equation}

Taking ensemble averages and using the independence of $\nu$ and $\xi$
to first order in the linear approximation (see ~\cite{galla_notes} for details about this point),

\begin{equation}
    \langle|\tilde{r}(0)|^2\rangle =
    \frac{\langle|\tilde{\nu}_R(0)|^2\rangle
    + \langle|\tilde{\xi}_R(0)|^2\rangle}
    {\left(1+\frac{\Gamma}{\gamma}\sigma_c\sigma_g\chi_S\right)^2} \,.
\end{equation}

Expanding the self-consistency relation
$\langle\eta_R(t)\,\eta_R(t')\rangle = \sigma_K^2 +
\frac{\sigma_c^2}{\gamma}\langle S(t)S(t')\rangle$
to second order in $\epsilon$,

\begin{equation}
    \langle\nu_R(t)\,\nu_R(t')\rangle =
    \frac{\sigma_c^2}{\gamma}\langle s(t)\,s(t')\rangle \,,\qquad
    \langle\nu_S(t)\,\nu_S(t')\rangle =
    \sigma_g^2\langle r(t)\,r(t')\rangle \,.
\end{equation}

For a stationary signal, the Wiener--Khinchin theorem gives

\begin{equation}
    \langle f(t)\,f(t-\tau)\rangle =
    \frac{1}{2\pi}\int_{-\infty}^{+\infty}\!d\omega\,
    e^{i\tau\omega}\langle|\tilde{f}(\omega)|^2\rangle \,,
\end{equation}

so that

\begin{equation}
    \langle|\tilde{\nu}_R(0)|^2\rangle =
    \frac{\sigma_c^2}{\gamma}\langle|\tilde{s}(0)|^2\rangle \,,\qquad
    \langle|\tilde{\nu}_S(0)|^2\rangle =
    \sigma_g^2\langle|\tilde{r}(0)|^2\rangle \,.
\end{equation}

\subsubsection{Summary and linear instability threshold}

Averaging over all components, with extinct ones ($R^*=0$ or $S^*=0$)
contributing zero to the fluctuations, we obtain

\begin{equation}
    \langle|\tilde{r}(0)|^2\rangle =
    \phi_R\,\frac{\frac{\sigma_c^2}{\gamma}
    \langle|\tilde{s}(0)|^2\rangle + 1}
    {\left(1+\frac{\Gamma}{\gamma}\sigma_c\sigma_g\chi_S\right)^2}
\end{equation}

\begin{equation}
    \langle|\tilde{s}(0)|^2\rangle =
    \phi_S\,\frac{\sigma_g^2\langle|\tilde{r}(0)|^2\rangle + 1}
    {\left(\Gamma\sigma_c\sigma_g\chi_R\right)^2} \,,
\end{equation}

where $\phi_R = w_0(\Delta_R)$ and $\phi_S = w_0(\Delta_S)$ are the
survival fractions.

Setting $X = \langle|\tilde{r}(0)|^2\rangle$,
$Y = \langle|\tilde{s}(0)|^2\rangle$,
$A = 1 + \frac{\Gamma}{\gamma}\sigma_c\sigma_g\chi_S$, and
$B = \Gamma\sigma_c\sigma_g\chi_R$, the system above reads

\begin{equation}
    X = \phi_R\,\frac{\frac{\sigma_c^2}{\gamma}Y+1}{A^2}\,,\qquad
    Y = \phi_S\,\frac{\sigma_g^2 X+1}{B^2} \,.
\end{equation}

Substituting the second relation into the first, we obtain
\begin{equation}
    X =
    \frac{
    \displaystyle \frac{\phi_R}{A^2}
    \left(1+\frac{\sigma_c^2\phi_S}{\gamma B^2}\right)
    }{
    \displaystyle 1-
    \frac{\phi_R\phi_S\sigma_c^2\sigma_g^2}
    {\gamma A^2B^2}
    }.
\end{equation}
The zero-frequency fluctuations diverge when the denominator 
vanishes. Using the DMFT fixed-point relations 
$\chi_R=\phi_R/A$ and $\chi_S=\phi_S/B$, together with 
$AB=\Gamma\sigma_c\sigma_g\phi_R$, we obtain the instability 
boundary
\begin{equation}
    \Gamma^2\phi_R=\frac{\phi_S}{\gamma},
\end{equation}
which translates into $S_a/M_a=\Gamma^2$.
\vspace{0.5cm}

\section{Generalisation to arbitrary resource supply}
\label{app:stability_general}

We derive a general linear stability threshold which can be used for any resource supply. The analytical form of the self-consistent equations depends on the type of resource supply, but surprisingly, we can obtain a general stability threshold.
For a general supply function $f_\alpha(R_\alpha)$, the dynamics are defined by
\begin{equation}
    \dot{R}_{\alpha} = f_{\alpha}(R_{\alpha})
    - R_{\alpha}\!\left(\sum_i C_{i\alpha}S_i - h_{R\alpha}\right)
\end{equation}

\begin{equation}
    \dot{S}_i = S_i\!\left(\sum_{\alpha}G_{i\alpha}R_{\alpha}
    - m_i + h_{S_i}\right) \ .
\end{equation}

This set of equations leads to:

\begin{equation}
    \dot{R} = f(R;\xi)
    - R(t)\!\left(\frac{\mu}{\gamma}M_S(t)
    + \frac{\Gamma}{\gamma}\sigma_c\sigma_g\!
    \int_0^t\! dt'\,G_S(t,t')R(t')
    - h_R(t) - \eta_R(t)\right)
\end{equation}

where $\xi$ denotes a possible random part of the supply, and

\begin{equation}
    \dot{S}(t) = S(t)\!\left(\mu M_R(t)
    - \Gamma\sigma_c\sigma_g\!
    \int_0^t\! dt'\,G_R(t,t')S(t')
    - m + h_S(t) + \eta_S(t)\right),
\end{equation}

with noise contributions:

\begin{equation}
    \langle\eta_R(t)\rangle = 0\,,\quad
    \langle\eta_R(t)\,\eta_R(t')\rangle =
    \frac{\sigma_c^2}{\gamma}\,Q_S(t,t')
\end{equation}

\begin{equation}
    \langle\eta_S(t)\rangle = 0\,,\quad
    \langle\eta_S(t)\,\eta_S(t')\rangle =
    \sigma_m^2 + \sigma_g^2\,Q_R(t,t') \,.
\end{equation}

At the fixed point the species abundance is

\begin{equation}
    S^* = 0\quad\text{or}\quad
    S^* = \frac{\mu M_R^* - m + h_S
    + \sqrt{\sigma_m^2+\sigma_g^2\,q_R}\;z_S}
    {\Gamma\sigma_c\sigma_g\chi_R} \,,
\end{equation}

and the resource abundance satisfies

\begin{equation}
    f(R^*;\xi^*) = R^*\!\left(\frac{\mu}{\gamma}M_S
    + \frac{\Gamma}{\gamma}\sigma_c\sigma_g\chi_S\,R^*
    - h_R - \sqrt{\frac{\sigma_c^2}{\gamma}q_S}\;z_R\right).
\end{equation}

We assume that this equation admits at most two solutions, $R^*=0$ and
$R^*\neq 0$. In the chemostat case there is a unique solution $R^*\neq 0$.
For supply functions proportional to $R$, $R^*=0$ also becomes a
solution; as in the logistic case, it can be shown to be stable under
appropriate conditions, and we assume this in what follows.

\subsection{Linear stability}
For the resources, linearisation around $R^*\neq 0$ gives

\begin{equation}
    \dot{r} = f'(R^*;\xi^*)\,r
    + R^*\!\left(-\frac{\Gamma}{\gamma}\sigma_c\sigma_g\!
    \int_0^t\! dt'\,G_S(t,t')r(t') + \nu_R(t) + \xi_R(t)\right)
    + r\!\left(-\frac{\mu}{\gamma}M_S^*
    - \frac{\Gamma}{\gamma}\sigma_c\sigma_g\chi_S R^* + \eta_R^*\right).
\end{equation}

Substituting the fixed-point equation for $R^*\neq 0$ to eliminate
$\eta_R^*$,

\begin{equation}
    \dot{r} = f'(R^*;\xi^*)\,r
    + R^*\!\left(-\frac{\Gamma}{\gamma}\sigma_c\sigma_g\!
    \int_0^t\! dt'\,G_S(t,t')r(t') + \nu_R(t) + \xi_R(t)\right)
    - \frac{f(R^*;\xi^*)}{R^*}\,r \,.
\end{equation}

The species perturbation equation is unchanged from the logistic case:

\begin{equation}
    \dot{s} = S^*\!\left(-\Gamma\sigma_c\sigma_g\!
    \int_0^t\! dt'\,G_R(t,t')s(t') + \nu_S(t) + \xi_S(t)\right).
\end{equation}

Taking Fourier transforms,

\begin{equation}
    i\omega\,\tilde{r}(\omega) = \left(f'(R^*;\xi^*)
    - \frac{f(R^*;\xi^*)}{R^*}
    - R^*\frac{\Gamma}{\gamma}\sigma_c\sigma_g\tilde{G}_S(\omega)\right)
    \tilde{r}(\omega)
    + R^*\!\left(\tilde{\nu}_R(\omega)+\tilde{\xi}_R(\omega)\right)
\end{equation}

\begin{equation}
    \tilde{r}(\omega) = \frac{R^*\!\left(\tilde{\nu}_R(\omega)
    + \tilde{\xi}_R(\omega)\right)}
    {i\omega - f'(R^*;\xi^*) + \frac{f(R^*;\xi^*)}{R^*}
    + R^*\frac{\Gamma}{\gamma}\sigma_c\sigma_g\tilde{G}_S(\omega)}
\end{equation}

\begin{equation}
    \tilde{s}(\omega) =
    \frac{\tilde{\nu}_S(\omega)+\tilde{\xi}_S(\omega)}
    {\dfrac{i\omega}{S^*} + \Gamma\sigma_c\sigma_g\tilde{G}_R(\omega)} \,.
\end{equation}

We define

\begin{equation}
    d(R^*,\xi^*) = \frac{1}{R^*}\!\left(\frac{f(R^*;\xi^*)}{R^*}
    - f'(R^*,\xi^*)\right),
\end{equation}

so that at $\omega=0$

\begin{equation}
    \tilde{r}(0) = \frac{\tilde{\nu}_R(0)+\tilde{\xi}_R(0)}
    {d + \frac{\Gamma}{\gamma}\sigma_c\sigma_g\chi_S}\,,\qquad
    \tilde{s}(0) = \frac{\tilde{\nu}_S(0)+\tilde{\xi}_S(0)}
    {\Gamma\sigma_c\sigma_g\chi_R} \,.
\end{equation}

Averaging over non-extinct components and noise,

\begin{equation}
    \langle|\tilde{s}(0)|^2\rangle =
    \phi_S\,\frac{\sigma_g^2\langle|\tilde{r}(0)|^2\rangle+1}
    {(\Gamma\sigma_c\sigma_g\chi_R)^2}
\end{equation}

\begin{equation}
    \langle|\tilde{r}(0)|^2\rangle =
    \left(\frac{\sigma_c^2}{\gamma}\langle|\tilde{s}(0)|^2\rangle+1\right)
    \phi_R\left\langle\left|
    \frac{1}{d+\frac{\Gamma}{\gamma}\sigma_c\sigma_g\chi_S}
    \right|^2\right\rangle_{\!R^*\neq 0} \,.
\end{equation}

Differentiating the fixed-point equation with respect to $h$ and taking
$h\to 0$,

\begin{equation}
    \frac{dR^*}{dh}\,f' = \frac{dR^*}{dh}\!\left(\frac{\mu}{\gamma}M_S
    + 2\frac{\Gamma}{\gamma}\sigma_c\sigma_g\chi_S R^*
    - \sqrt{\frac{\sigma_c^2 q_S}{\gamma}}\,z_R\right) - R^* \,.
\end{equation}

Again, the field $h$ is local, applied to one specific resource and thus we do not derive the order parameters $M_S$ and $\chi_S$ in the expression above. Combined with $f/R^* = \frac{\mu}{\gamma}M_S
+ \frac{\Gamma}{\gamma}\sigma_c\sigma_g\chi_S R^*
- h - \sqrt{\frac{\sigma_c^2}{\gamma}q_S}\,z_R$, this gives

\begin{equation}
    \left(\frac{dR^*}{dh}\right)_{\!R^*\neq 0} =
    \frac{1}{d + \frac{\Gamma}{\gamma}\sigma_c\sigma_g\chi_S} \,.
\end{equation}

Since $(dR^*/dh)_{R^*=0} = 0$ (the zero solution does not shift with
$h$), we have

\begin{equation}
    \left|\left\langle\frac{dR^*}{dh}\right\rangle\right|^2 =
    \phi_R^2\left|\left\langle\frac{dR^*}{dh}
    \right\rangle_{\!R^*\neq 0}\right|^2 \,.
\end{equation}

Substituting into the stability boundary condition,

\[
\boxed{
\frac{S_a}{M_a} < \Gamma^2\,\mathcal{A}\,,\qquad
\mathcal{A} = \frac{\left|\left\langle\dfrac{dR^*}{dh}
\right\rangle_{\!R^*\neq 0}\right|^2}
{\left\langle\left|\dfrac{dR^*}{dh}\right|^2
\right\rangle_{\!R^*\neq 0}} \,.
}
\]

Using the self-consistent equation for $\chi_S$:
\begin{equation}
    \frac{\Gamma}{\gamma}\sigma_c\sigma_g \chi_S = \frac{1}{\gamma} \frac{\phi_S}{\chi_R} 
\end{equation}
along with the condition $
    \chi_R = \phi_R \chi_{Ra}$ --- where $\chi_R^a = \left\langle \frac{dR^*}{dh} \right\rangle_{R^* \neq 0}$ --- we obtain:

\begin{equation}
    \chi_{\alpha}^a = \frac{1}{d_{\alpha} + \frac{S_a}{M_a} \frac{1}{\chi_R^a}}=  \frac{\chi_R^a}{d_{\alpha} \chi_R^a + \frac{S_a}{M_a}} \ .
\end{equation}

Then, defining the self per capita growth rate $
    a_{\alpha}(R_{\alpha}) = \frac{f_{\alpha}(R_{\alpha})}{R_{\alpha}}$, we can recast 
$  d_{\alpha} = - \frac{d a_{\alpha}}{d R_{\alpha}}$.
Eventually:

\begin{equation}
    \chi_{\alpha}^a = \frac{\chi_R^a}{\frac{S_a}{M_a} - \chi_R^a \frac{d a_{\alpha}}{d R_{\alpha}}}
\end{equation}

\vspace{0.5cm}

\section{Dictionary: from random matrix theory to DMFT}
\label{app:susceptibilities}

We give some definitions of useful quantities in the context of multi-dimensional dynamics and in the context of one-dimensional mean-field effective dynamics, making the link between the two approaches. In order to avoid confusions, quantities with one or more indices will be written in bold. For example a matrix $\textbf{M} = \{M_{ij} \}_{i,j}$ or a vector $\mathbf{x}=\{x_i\}_i$.

\subsection{Matrix theory}

To study the stability of a fixed point, we consider how the fixed point $\mathbf{x}^*$ responds to a perturbation of the
environmental parameters $\mathbf{h}$. In many ecosystem models,
including Lotka--Volterra and MacArthur models, the vector field
takes the form
\begin{equation}
    \frac{d\mathbf{x}}{dt} =
    \mathbf{D}(\mathbf{x})\bigl(\mathbf{g}(\mathbf{x})
    + \mathbf{h}\bigr) + \boldsymbol{\lambda}\,,
\end{equation}
where $\mathbf{D}(\mathbf{x})$ is the diagonal matrix with the
components of $\mathbf{x}$ on its diagonal and $\boldsymbol{\lambda}$
is an immigration rate. The sensitivity of the fixed point to
perturbations of $\mathbf{h}$ is encoded in the susceptibility matrix
\begin{equation}
    \boldsymbol{\chi} = \frac{\partial \mathbf{x}^*}{\partial \mathbf{h}}\,.
\end{equation}
Expanding around $\mathbf{x}^*(\mathbf{h})$ at $\mathbf{h}+\boldsymbol{\epsilon}$
and subtracting the fixed-point equation at $\mathbf{h}$ yields
\begin{equation}
    \mathbf{J}(\mathbf{x}^*)\,\boldsymbol{\chi} =
    -\mathbf{D}(\mathbf{x}^*)\,,
\end{equation}
where $\mathbf{J} = \partial\mathbf{f}/\partial\mathbf{x}$ is the
Jacobian. When $\mathbf{J}$ is invertible,
\begin{equation}
    \boldsymbol{\chi} =
    -\mathbf{J}(\mathbf{x}^*)^{-1}\mathbf{D}(\mathbf{x}^*)\,.
\end{equation}
Note that the dynamics following a perturbation obey
$d\,\delta\mathbf{x}/dt = \mathbf{J}\,\delta\mathbf{x}
+ \mathbf{D}\,\boldsymbol{\epsilon}$, so dynamical stability
implies environmental stability, and the two notions coincide
in several models of interest~\cite{stone}.

In the absence of immigration, the Jacobian decomposes into an
extinct block, with diagonal entries $J_{ii} = g_i + h_i < 0$
(always stable), and a block restricted to the surviving species,
$J_4 = D(x_a)\mathbf{A}$, where $A_{ij} = \partial g_i/\partial x_j$.
Solving the block susceptibility equation gives $\boldsymbol{\chi}_1
= \boldsymbol{\chi}_2 = \mathbf{0}$ and
\begin{equation}
    \boxed{\boldsymbol{\chi}_{\mathrm{alive}} =
    -\left(\mathbf{A}_{\mathrm{alive}}\right)^{-1}\,.}
\end{equation}
In the presence of immigration, all species are generically alive and
the Jacobian reads $\mathbf{J} = \mathbf{D}(\mathbf{x})\mathbf{A}
- \mathbf{D}(\mathbf{x})^{-1}\mathbf{D}(\boldsymbol{\lambda})$,
giving
\begin{equation} \boxed{ \boldsymbol{\chi} = \left( \mathbf{D}(\mathbf{x}^*) ^{-2}\mathbf{D}(\boldsymbol{\lambda}) - \mathbf{A} \right)^{-1} } \end{equation}

\subsection{Dynamical susceptibility}

When the environmental perturbation $\boldsymbol{\epsilon}(t)$ varies
in time, the linear response is
\begin{equation}
    \delta x_i(t) = \sum_j \int\!dt'\,
    G_{ij}(t,t')\,\epsilon_j(t')\,,\qquad
    G_{ij}(t,t') = \frac{\delta x_i(t)}{\delta h_j(t')}\,.
\end{equation}
Under time-translation invariance, $G_{ij}(t,t') = G_{ij}(t-t')$,
the static susceptibility is recovered as $\chi_{ij} =
\int_0^{+\infty}d\tau\,G_{ij}(\tau)$, and in the Fourier domain
the response function satisfies
\begin{equation}
    \tilde{\mathbf{G}}(\omega) =
    \bigl( i\omega\mathbf{1} - \mathbf{J} \bigr)^{-1}\mathbf{D}\,.
\end{equation}

The Fourier response $\tilde{\mathbf{G}}$ is strictly linked to the \emph{resolvent} of the Jacobian:
\begin{equation}
    \tilde{\mathbf{G}} = \boldsymbol{\mathcal{G}}_J(i\omega) \mathbf{D}
\end{equation}

with the resolvent

\begin{equation}
    \boldsymbol{\mathcal{G}}_J(z) = \left( \mathbf{1} z - \mathbf{J} \right)^{-1}
\end{equation}

and if we focus more specifically on the static part:

\begin{equation}
    \boldsymbol{\chi} = \tilde{\mathbf{G}}(0) 
\end{equation}

We can focus more specifically on the logistic MacArthur model, taking the alive part $\mathbf{J} = \mathbf{D} \mathbf{A}$ with 

\begin{equation}
    \mathbf{A} = 
    \begin{pmatrix}
        -\mathbf{D}(\mathbf{g}) & -\mathbf{C}^T \\
        \mathbf{G} & 0
    \end{pmatrix}
\end{equation}

This leads us to

\begin{equation}
    \boldsymbol{\chi} = -
\begin{pmatrix}
-\mathbf{D}_g^{-1} + \mathbf{D}_g^{-1}\mathbf{C}^T\,\mathbf{W}\,\mathbf{G}\,\mathbf{D}_g^{-1} & \mathbf{D}_g^{-1}\mathbf{C}^T\,\mathbf{W} \\
-\mathbf{W}\,\mathbf{G}\,\mathbf{D}_g^{-1} & -\mathbf{W} 
\end{pmatrix}
\end{equation}

with $\mathbf{W} = \left(\mathbf{G}\,\mathbf{D}_g^{-1}\,\mathbf{C}^T\right)^{-1}$ \ .
As simple example, for $\mathbf{g}=1$, one obtains: $
    \boldsymbol{\chi}_{RR} = \mathbf{1} - \mathbf{C}^T\, \left(\mathbf{G}\,\,\mathbf{C}^T\right)^{-1} \,\mathbf{G}$.

Taking the trace of this:
\begin{equation}
    \chi_R = \frac{1}{M} \text{Tr} \left( \boldsymbol{\chi}_{RR} \right) = \frac{1}{M} \left( \text{Tr}(\mathbf{1}_{M_a}) - \text{Tr} \left( (\mathbf{G} \mathbf{C}^T)^{-1} \mathbf{G} \mathbf{C}^T \right) \right)
\end{equation}

\begin{equation}
    \chi_R = \frac{1}{M} \left( \text{Tr}(\mathbf{1}_{M_a}) - \text{Tr} (\mathbf{1}_{S_a}) \right) = \phi_R - \frac{\phi_S}{\gamma}
\end{equation}

which is equivalent to our result obtained from the DMFT.

\subsection{From matrices to mean field}

It is worth noticing that in the DMFT formalism, the response functions and susceptibilities appear as scalars
rather than matrices. In the original system, if every components are coupled (fully connected network) and statistically equivalent, then it is possible to map the system to an effective stochastic process of the form

\begin{equation}
    \dot{x} = x\bigl(\cdots + h \bigr) + \lambda \,,\qquad
    \underline{\underline{G}} = \frac{\delta \underline{x}}{\delta \underline{h}} \,,
\end{equation}

In our context, the DMFT scalar susceptibility is related to the susceptibility matrix by

\begin{equation}
    G = \frac{1}{N}\sum_i G_{ii} = \frac{1}{N}\mathrm{Tr}(\mathbf{G})
    \,,\qquad
    \chi = \int_0^{+\infty}\!dt'\,G(t,t') =
    \frac{1}{N}\mathrm{Tr}(\boldsymbol{\chi}) \,.
\end{equation}

This correspondence is not fully general and follows from the fact that the interaction coefficients $C_{i0}$ and $G_{j0}$ are independent for $i\neq j$, as becomes explicit in the cavity derivation of Section~\ref{app:cavity}. More generally, it is true when the interactions between pairs $(i,j)$ and $(i,k)$ of components are independent of each other, which is generally true in every model used  in the literature (there can be correlations between $(i,j)$ and $(j,i)$). Another way to see it is to develop the generating functional formalism but keeping as long as possible the $h_i$'s being different over components. In this context, by definition
\begin{equation}
    \underline{\underline{G}} = -i \underline{\underline{K}} = -i \frac{1}{N}\left\langle \underline{\mathbf{x}} \cdot \underline{\hat{\mathbf{x}}} \right\rangle 
\end{equation}
which can be obtained from:
\begin{equation}
    -i \frac{1}{N}\left\langle \underline{\mathbf{x}} \cdot \underline{\hat{\mathbf{x}}} \right\rangle = \frac{1}{N} \frac{\partial}{\partial \underline{\mathbf{h}}} \cdot \left\langle \underline{\mathbf{x}} \right\rangle
\end{equation}
More explicitly:
\begin{equation}
    \underline{\underline{G}} = \frac{1}{N}\sum_{i}  \frac{\partial  \left\langle \underline{x_i} \right\rangle }{\partial \underline{h_i}}
\end{equation}
which can be rewritten as:

\begin{equation}
    \underline{\underline{G}} = \frac{1}{N}\left\langle \text{Tr} \left( \underline{\underline{\mathbf{G}}} \right) \right\rangle 
\end{equation}
When the external fields are set to the same value, the components 
become statistically equivalent within each population. Assuming 
self-averaging of the normalised trace in the thermodynamic limit, 
the response function of the representative effective process 
coincides with the empirical average of the diagonal response 
functions:
\begin{equation}
    \boxed{
    \underline{\underline{G}} 
    = \left\langle \underline{\underline{\mathbf{G}_{ii}}} 
    \right\rangle_i 
    = \lim_{N\to\infty}\frac{1}{N}
    \operatorname{Tr}\left(\underline{\underline{\mathbf{G}}}\right).
    }
\end{equation}
This identification relies on self-averaging rather than on the 
statistical independence of the individual diagonal responses. 
It also clarifies why, when computing $\chi_R$ (or $\chi_S$), 
we differentiate with respect to the local field $h$ while keeping 
the macroscopic order parameters fixed: in the thermodynamic limit, 
a local perturbation does not modify the statistical properties 
of the effective bath.

\end{document}